\documentclass[12pt]{article}

\usepackage[T1]{fontenc}
\usepackage[margin=1in]{geometry}
\usepackage[nodisplayskipstretch]{setspace}
\usepackage[stretch=10,shrink=10]{microtype}
\usepackage{amsmath,amsthm,amssymb,mathbbol}
\usepackage{newtxtext}
\usepackage{enumitem}
\usepackage{titlesec}
\usepackage{caption}
\usepackage{tikz}
\usetikzlibrary{arrows.meta,calc,decorations.pathreplacing,positioning}
\usepackage[authoryear]{natbib}
\usepackage{hyperref}
\usepackage[nameinlink]{cleveref}

\hypersetup{
  colorlinks=true,
  linkcolor={red!80!black},
  citecolor={black!50!blue},
  urlcolor=blue,
  bookmarksnumbered=true,
  pdftitle={Comment on "Bayesian Learning in Social Networks": Social Learning with Bounded Beliefs},
  pdfauthor={Xiaoyu Chen},
  pdfsubject={Theorems 3(c) and 4 of Acemoglu et al. (2011)},
  pdfkeywords={Social learning, observation networks, bounded private beliefs}
}

\setlist[enumerate]{itemsep=0pt, topsep=3pt}
\titlespacing*{\section}{0pt}{2.0ex plus .2ex minus .2ex}{1.2ex plus .2ex minus .2ex}
\titlespacing*{\subsection}{0pt}{2.0ex plus .2ex minus .2ex}{1.2ex plus .2ex minus .2ex}
\newtheorem{theorem}{Theorem}
\newtheorem{proposition}{Proposition}
\newtheorem{lemma}{Lemma}
\newtheorem*{originaltheorem}{Published Theorem 3}
\newtheorem*{publishedfour}{Published Theorem 4}
\newtheorem*{originallemma}{Lemma 12}

\tikzset{
  observations/.style={black, font=\small,
    line width=.55pt},
  agent/.style={draw=black,circle,minimum size=9.5mm,inner sep=1.5pt,
    fill=white,outer sep=.6pt},
  several/.style={draw=black,rectangle,minimum width=13mm,
    minimum height=8.5mm,inner sep=2pt,fill=white,outer sep=.6pt},
  sees/.style={-{Stealth[length=2.2mm,width=1.6mm]},shorten >=.7pt},
  detail/.style={font=\footnotesize,inner sep=2.2pt,align=center}
}

\newcommand{\PP}{\mathbb{P}}
\newcommand{\Ps}{\mathbb{P}_{\sigma}}
\newcommand{\FF}{\mathbb{F}}
\newcommand{\QQ}{\mathbb{Q}}
\newcommand{\bh}{\overline{\beta}}
\newcommand{\bl}{\underline{\beta}}
\DeclareMathOperator{\Bin}{Bin}

\begin{document}

\title{Comment on ``Bayesian Learning in Social Networks'': Social Learning with Bounded Beliefs}
\author{Xiaoyu Chen\thanks{Graduate School of Economics, The University of Tokyo. Email: xychen@g.ecc.u-tokyo.ac.jp. I used ChatGPT and Claude to help develop the proofs and write this note. All errors are my own.}}
\date{December 20, 2026}
\maketitle

\begin{abstract}
Theorems~3(c) and~4 of \citet{acemoglu_bayesian_2011} concern whether asymptotic learning is possible with bounded private beliefs. Both are incorrect as stated, and we provide counterexamples. For Theorem~3(c), we construct a deterministic network in which asymptotic learning occurs although private beliefs are bounded and each agent observes a bounded number of predecessors. For Theorem~4, we construct a stochastic network in which asymptotic learning fails although infinitely many agents act on their own signals and the probability of observing the entire history tends to one. Alternative conditions are provided for both results.

\end{abstract}

\section{Introduction}

\citet{acemoglu_bayesian_2011} study observational learning, a literature initiated by \citet{banerjee_simple_1992} and \citet{BHW1992}, in networks where each agent observes only her neighbors rather than everybody who acted before her. They ask which networks lead to learning when private beliefs are unbounded and when they are bounded. It is well known that agents with bounded private beliefs do not learn in the complete network, where everybody observes all her predecessors \citep{smith_pathological_2000}. \citet{acemoglu_bayesian_2011} show that the answer is richer in general networks, where learning may fail or occur depending on who observes whom. This note is about two of their results on asymptotic learning with bounded private beliefs. Theorem~3(c) describes networks in which agents do not learn, and Theorem~4 describes networks in which they do. We show that both are incorrect as stated.

Theorem~3(c) says that agents with bounded private beliefs do not learn in a class of networks where each of them observes only a bounded number of predecessors. We construct a deterministic network in this class in which they do learn (our \Cref{thm:learning}). The bound on the number of observed predecessors depends only on the distribution of private signals. The published proof looks at a history in which the first $K$ agents all choose one. It argues that, if $K$ is large enough, every later agent also chooses one, whatever her signal. In state~0 all of them would be wrong, so agents could not learn. The problem is that such a history may have probability zero. In our network, every finite sequence of private signals has positive probability. Yet for some $K$ the first $K$ agents never all choose one, even if all their signals favor one. Whether learning is possible in a deterministic network with bounded private beliefs was an open question in the literature \citep{bikhchandani_information_2024}. In independent work, \citet{sugano_social_2026} also answers this question and obtains learning in every equilibrium for a broader class of signal structures with bounded private beliefs, with a construction that is consistent with Theorem~3(c).

We provide an alternative impossibility result for learning with bounded private beliefs. We say that two agents make \emph{separate judgments} if neither observed the other. We show that agents with bounded private beliefs do not learn if nobody ever observes two separate judgments (\Cref{prop:separate}). In other words, a society of such agents learns only if someone listens to two people who did not listen to one another. The result covers, for example, the complete network, the network where everyone observes her $M$ immediate predecessors, and networks where each agent has at most one neighbor. It holds in stochastic as well as deterministic networks.

Theorem~4 describes a class of stochastic networks in which asymptotic learning occurs even with bounded private beliefs. The key idea is that a stochastic network can bring new information into the learning process. For example, some agents may by chance observe nobody and therefore act on their own signals. The literature calls such agents ``sacrificial lambs'' \citep{bikhchandani_information_2024}. The statement of the theorem, however, places no further restriction on the other neighborhoods in which agents observe only part of the history. We construct a counterexample that exploits this gap (our \Cref{thm:dissent}), and we provide an alternative sufficient condition for asymptotic learning in stochastic networks with bounded private beliefs (our \Cref{thm:rates}).

The note is organized as follows. \Cref{sec:model} describes the model. \Cref{sec:original,sec:dissent} present the counterexamples to Theorems~3(c) and~4, respectively, together with our alternative conditions. All proofs are in \Cref{app:proofs}. \Cref{app:fail} explains where the published proofs fail.

\section{Model}\label{sec:model}

The model is taken from \citet[Sections~2 and~3]{acemoglu_bayesian_2011}. The state $\theta$ is either zero or one, with equal probabilities. Agents $n\in\mathbb N$ act one after another. Agent $n$ chooses $x_n\in\{0,1\}$ and wants to match the state. Her payoff is $u_n(x_n,\theta)=\mathbb{1}\{x_n=\theta\}$. Before acting, she receives a private signal $s_n$. Given $\theta$, the signals are drawn independently from a distribution $\FF_\theta$ on a signal space $\overline S$. The signal structure $(\FF_0,\FF_1)$ is arbitrary, except that $\FF_0$ and $\FF_1$ are distinct and absolutely continuous with respect to each other.

Agent $n$ also observes the actions of some of her predecessors. Her neighborhood $B(n)\subseteq\{1,\ldots,n-1\}$ is drawn from a distribution $\QQ_n$. The draws are independent across agents and independent of the state and signals. The network topology $\{\QQ_n\}_{n\in\mathbb N}$ is common knowledge. It is deterministic if each $\QQ_n$ is a point mass. Altogether, agent $n$ observes $I_n=\{s_n,B(n),x_k\text{ for all }k\in B(n)\}$. She knows who her neighbors are, but not whom they observed \citep[footnote~7 and equation~(3.1)]{acemoglu_bayesian_2011}.

A profile $\sigma=\{\sigma_n\}_{n\in\mathbb N}$ of strategies $x_n=\sigma_n(I_n)$ induces the probability measure $\Ps$. Let $\Sigma$ denote the set of pure strategy perfect Bayesian equilibria. Asymptotic learning occurs in $\sigma$ if $\Ps(x_n=\theta)\to 1$, that is, if late agents are almost always right.

Agent $n$ learns from her signal and from her neighbors. Her private belief and her social belief are
\[
  p_n=\PP(\theta=1\mid s_n)\qquad\text{and}\qquad
  q_n=\Ps(\theta=1\mid B(n),x_k,\ k\in B(n)).
\]
In every equilibrium $\sigma\in\Sigma$, she chooses one if $p_n+q_n>1$ and zero if $p_n+q_n<1$ \citep[Proposition~2]{acemoglu_bayesian_2011}. Equilibria can differ in how they break ties.

It is often convenient to express beliefs as odds. Since the prior is uniform, Bayes' rule gives
\begin{equation}\label{eq:odds}
  \frac{\Ps(\theta=1\mid A)}{\Ps(\theta=0\mid A)}
  =\frac{\Ps(A\mid\theta=1)}{\Ps(A\mid\theta=0)}
\end{equation}
for any event $A$ that has positive probability in both states. The left side is the \emph{odds} of state~1 given $A$, and the right side is the \emph{likelihood ratio} of $A$ in favor of state~1. For state~0 we take the reciprocals. The likelihood ratios of conditionally independent observations multiply. In particular, $p_n/(1-p_n)$ is the likelihood ratio $\frac{d\FF_1}{d\FF_0}(s_n)$ of the private signal, and agent $n$'s odds of state~1 given $I_n$ are the product of $p_n/(1-p_n)$ and $q_n/(1-q_n)$.

Let $\bl$ and $\bh$ be the lower and upper end points of the support of $p_n$. Private beliefs are \emph{bounded} if $\bl>0$ and $\bh<1$ \citep[Definition~4]{acemoglu_bayesian_2011}. In this case let
\[
  r=\max\left\{\frac{\bh}{1-\bh},\,\frac{1-\bl}{\bl}\right\}>1 .
\]
The likelihood ratio of a private signal then lies between $1/r$ and $r$ almost surely. If the odds of a state exceed $r$ before agent $n$ sees her signal, the agent's action is independent of her signal.

\section{Theorem 3(c) of \texorpdfstring{\citet{acemoglu_bayesian_2011}}{Acemoglu et al. (2011)}}\label{sec:original}

\subsection{Theorem and counterexample}

\begin{originaltheorem}[\citealp{acemoglu_bayesian_2011}, p.~1214]
Suppose $(\FF_0,\FF_1)$ has bounded private beliefs and the network topology $\{\QQ_n\}_{n\in\mathbb N}$ satisfies at least one of the following conditions.
\begin{enumerate}[label=\textup{(\alph*)},leftmargin=2.2em]
\item $B(n)=\{1,\ldots,n-1\}$ for every $n$.
\item $|B(n)|\le 1$ for every $n$.
\item For some finite $M$, $|B(n)|\le M$ for all $n$ and $\lim_{n\to\infty}\max_{b\in B(n)} b=\infty$ almost surely.
\end{enumerate}
Then asymptotic learning does not occur in any equilibrium $\sigma\in\Sigma$.
\end{originaltheorem}

Our comment is about part~(c). The proof assumes that, for every finite $K$, the first $K$ agents all choose one with positive probability. This sounds innocent, since all of them may receive signals in favor of one. But in the network that we construct below, some agent $n_0$ chooses zero whenever all agents before her chose one. \Cref{app:fail} shows where the proof uses the assumption.

Binary signals are enough for the counterexample. Let $\overline S=\{0,1\}$, and suppose that the signal matches the state with probability $\bh\in(1/2,1)$, that is, $\FF_i(\{i\})=\bh$ for $i\in\{0,1\}$. Write $\bl=1-\bh$. Then $p_n$ equals $\bh$ if $s_n=1$ and $\bl$ if $s_n=0$, so private beliefs are bounded with $r=\bh/\bl$. The signal multiplies the odds of state~1 by $r$ if $s_n=1$ and divides them by $r$ if $s_n=0$. We use the equilibrium $\sigma\in\Sigma$ in which ties favor the private signal, so that $x_n=s_n$ if $p_n+q_n=1$. Agent $n$ then follows her signal if $q_n\in[\bl,\bh]$ and ignores it otherwise.

\begin{theorem}\label[theorem]{thm:learning}
Suppose signals are binary. For every $\bh\in(1/2,1)$ there exist a deterministic network topology $\{\QQ_n\}_{n\in\mathbb N}$ and a finite bound \mbox{$M=M(\bh)$} such that, in the equilibrium in which ties favor the private signal,
\[
  |B(n)|\le M\ \text{for all } n,\qquad
  \lim_{n\to\infty}\min_{b\in B(n)}b=\infty,\qquad
  \lim_{n\to\infty}\Ps(x_n=\theta)=1.
\]
\end{theorem}

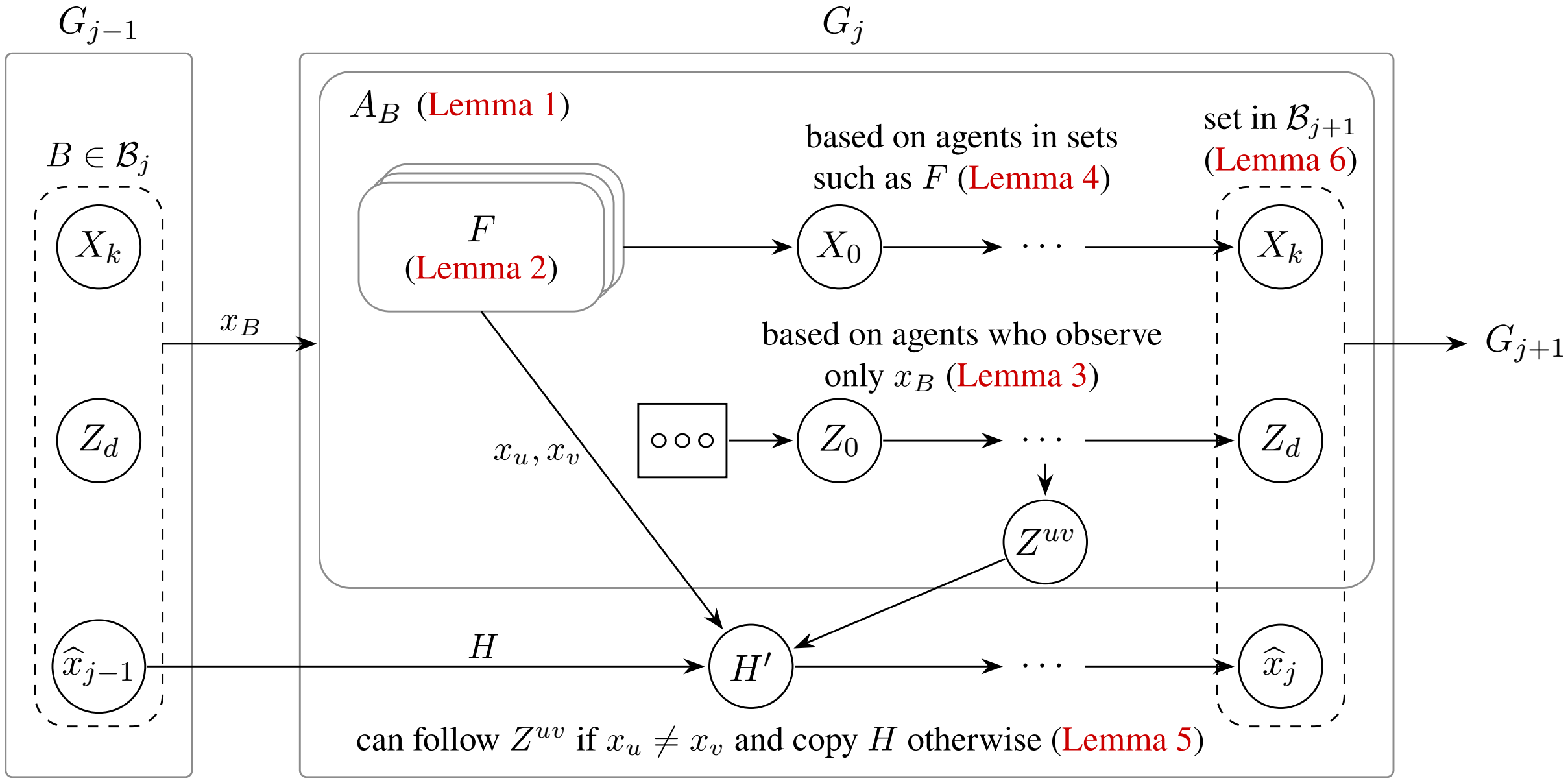
\begin{figure}[!htb]
\centering
\begin{tikzpicture}[observations,y=.94cm,
    agent/.append style={minimum size=8.5mm,inner sep=1pt},
    several/.append style={minimum width=9mm,minimum height=7.5mm},
    group/.style={draw=black!45,rounded corners=2pt},
    region/.style={draw=black!45,rounded corners=9pt},
    three/.style={dashed,rounded corners=9pt}]
  \draw[group] (0,-1.2) rectangle (1.9,6.65);
  \draw[group] (3.0,-1.2) rectangle (14.15,6.65);
  \node at (.95,6.95) {$G_{j-1}$};
  \node at (8.55,6.95) {$G_j$};
  \draw[three] (.3,-.65) rectangle (1.6,5.2);
  \node[detail] at (.95,5.5) {$B\in\mathcal B_j$};
  \node[agent] at (.95,4.55) {$X_k$};
  \node[agent] at (.95,2.45) {$Z_d$};
  \node[agent] (old) at (.95,0) {$\widehat x_{j-1}$};
  \draw[region] (3.2,.85) rectangle (13.95,6.45);
  \node[anchor=west] at (3.35,6.07) {$A_B$};
  \node[detail,anchor=west] at (4.1,6.07) {(\Cref{lem:copy})};
  \draw[sees] (1.6,3.5) -- node[detail,above] {$x_B$} (3.2,3.5);
  \foreach \s in {.2,.1}
    \draw[region] (3.6+\s,3.85+\s) rectangle (6.1+\s,5.25+\s);
  \draw[region,fill=white] (3.6,3.85) rectangle (6.1,5.25);
  \node at (4.85,4.75) {$F$};
  \node[detail] at (4.85,4.3) {(\Cref{lem:disagree})};
  \node[agent] (X0) at (8.5,4.55) {$X_0$};
  \node (Xd) at (10.6,4.55) {$\cdots$};
  \node[agent] (X) at (13.0,4.55) {$X_k$};
  \draw[sees] (6.3,4.55) -- (X0);
  \draw[sees] (X0) -- (Xd);
  \draw[sees] (Xd) -- (X);
  \node[detail] at (9.75,5.5) {based on agents in sets\\such as $F$ (\Cref{lem:position})};
  \node[several] (S) at (6.9,2.45) {};
  \foreach \x in {6.66,6.9,7.14}
    \draw (\x,2.45) circle (.07);
  \node[agent] (Z0) at (8.5,2.45) {$Z_0$};
  \node (Zd) at (10.6,2.45) {$\cdots$};
  \node[agent] (Z) at (13.0,2.45) {$Z_d$};
  \node[agent] (Za) at (10.6,1.35) {$Z^{uv}$};
  \draw[sees] (S) -- (Z0);
  \draw[sees] (Z0) -- (Zd);
  \draw[sees] (Zd) -- (Z);
  \draw[sees] (Zd) -- (Za);
  \node[detail] at (9.75,3.35) {based on agents who observe\\
    only $x_B$ (\Cref{lem:combine})};
  \node[agent] (Hp) at (7.6,0) {$H'$};
  \node (Hd) at (10.6,0) {$\cdots$};
  \node[agent] (new) at (13.0,0) {$\widehat x_j$};
  \draw[sees] (old) -- node[detail,above,pos=.6] {$H$} (Hp);
  \draw[sees] (4.85,3.85) -- node[detail,left,pos=.45] {$x_u,x_v$} (Hp);
  \draw[sees] (Za) -- (Hp);
  \draw[sees] (Hp) -- (Hd);
  \draw[sees] (Hd) -- (new);
  \node[detail] at (7.9,-.82) {can follow $Z^{uv}$ if $x_u\ne x_v$
    and copy $H$ otherwise (\Cref{lem:improve})};
  \draw[three] (12.35,-.65) rectangle (13.65,5.2);
  \node[detail] at (13.0,5.7) {set in $\mathcal B_{j+1}$\\(\Cref{lem:next})};
  \node (next) at (15.5,3.5) {$G_{j+1}$};
  \draw[sees] (13.65,3.5) -- (next);
\end{tikzpicture}
\caption{The construction for one $B\in\mathcal B_j$. Every agent in $A_B$ observes $x_B$. The stacked frames represent copies of $F$, and the three circles represent agents who observe only $x_B$. The dashed frames mark a triple for $G_j$ and one for $G_{j+1}$. \Cref{app:bounded} gives the details.}\label{fig:symbols}
\end{figure}

The idea of the proof is as follows. The lemmas cited below are proved in \Cref{app:bounded} and marked in \Cref{fig:symbols}. We divide the agents into consecutive finite groups $G_1,G_2,\ldots$. The task of $G_j$ is to produce a decision $\widehat x_j$ with error probability at most $2^{-j}$. The same bound holds for every agent in $G_{j+1}$, who can copy a decision at least as accurate.

If all members of $G_j$ copied $\widehat x_{j-1}$, nothing would be gained. The group needs new information, and this can come only from private signals. But an agent uses her signal only if the odds of state~1 given the actions she observes lie in $[1/r,r]$, so the network must keep the odds of some agents in this interval. For $j\ge2$, we choose a finite collection $\mathcal B_j$ of triples $B$ in $G_{j-1}$, each including the agent who chose $\widehat x_{j-1}$ (\Cref{fig:symbols}). Whatever the signals, at least one triple leaves the odds of state~1 given $x_B=(x_i)_{i\in B}$ in $[1/\sqrt r,\sqrt r]$.

For each $B$, the agents in $A_B\subseteq G_j$ observe $x_B$ and otherwise only earlier members of $A_B$. They agree if the odds fall outside $[1/r,r]$ (\Cref{lem:copy}). We construct $F\subseteq A_B$ so that both actions occur in $F$ if the odds lie in $[1/\sqrt r,\sqrt r]$ (\Cref{lem:disagree}). Disagreement thus tells us that agents seeing only $x_B$ follow their signals. We combine several such signals into $Z_0$, then two decisions $Z_d$ based on disjoint sets of agents into $Z_{d+1}$. Given any $x_B$ with odds in $[1/r,r]$, the error probability of $Z_d$ tends to zero in either state as $d$ grows (\Cref{lem:combine}).

The group can now improve on $\widehat x_{j-1}$. Start with $H=\widehat x_{j-1}$. There are $h$ pairs of agents within the sets $F$, and at least one pair disagrees whenever $H$ is wrong. Some fixed pair $(u,v)$ therefore disagrees on at least $1/h$ of these occasions. Imagine a new agent who copies $H$ when this pair agrees and otherwise follows $Z^{uv}$, a $Z_d$ based on agents outside $F$. For large $d$ this rule corrects more errors than it introduces. The agent need not use the rule, but her optimal decision $H'$ does at least as well. Repeating this step yields $\widehat x_j$ (\Cref{lem:improve}).

For $G_{j+1}$ we form triples of agents choosing $\widehat x_j$, $X_k$ and $Z_d$. We combine actions across copies of $F$ into $X_k$. Given any $x_B$ with odds in $[1/r,r]$, the error probability of $X_k$ tends to zero in either state as $k$ grows (\Cref{lem:position}). For odds in $[1/\sqrt r,\sqrt r]$, both actions occur in every copy of $F$, so we can find one $X_k$ that differs from some $Z_d$ at each level $0\le d\le d_*$. For each such $d$, consider the odds of state~1 given $\widehat x_j$, this $X_k$ and this $Z_d$. We choose $k$ large enough that at $d=0$ the more likely state is the one chosen by $X_k$, then $d_*$ large enough that at $d=d_*$ it is the one chosen by $Z_d$. The odds change by a factor of at most $r$ from one $d$ to the next, so some triple again leaves them in $[1/\sqrt r,\sqrt r]$ (\Cref{lem:next}). We fix all links in advance, within or between consecutive groups. The number of steps can grow while neighborhood sizes remain bounded.

\subsection{A necessary condition for learning}

A group of agents makes \emph{separate judgments} if no member observes another's action. They may have neighbors in common. For a finite set $A$, let $d(A)$ be the largest number of its members who make separate judgments. For each realization of the network,
\[
 d(A)=\max\bigl\{|P|:P\subseteq A,\ B(j)\cap P=\varnothing
                          \text{ for every }j\in P\bigr\}.
\]

\begin{proposition}[Separate judgments]\label[proposition]{prop:separate}
Suppose private beliefs are bounded and
\[
 d(B(n))\le 1\qquad\text{almost surely for every }n.
\]
Then asymptotic learning does not occur in any equilibrium.
\end{proposition}

The condition says that whenever agent $n$ observes two agents $i<j$, agent $j$ has observed $i$. Otherwise $i$ and $j$ would have made separate judgments. It holds if everyone observes the entire history, and also if everyone observes at most one predecessor. The proposition thus covers parts~(a) and~(b) of Published Theorem~3. The condition also holds if everyone observes her $M$ immediate predecessors, that is, if $B(n)=\{\max\{1,n-M\},\ldots,n-1\}$.

To see why learning fails, suppose that agent~$n$ observes someone, and let $j=\max B(n)$. Every action that $n$ observes is either $j$'s own or one that $j$ observed. The actions that $n$ observes thus reveal no more than those of $j$ and her neighbors. Now add agent $n$'s own action. If the odds of one state already exceed $r$, her action does not depend on her signal and leaves the odds unchanged. Otherwise the odds of either state are at most $r$. Her action reveals at most her signal, which raises them by a factor of at most $r$, to at most $r^2$. In \Cref{app:separate} we show by induction that the odds of either state given an agent's neighborhood, her neighbors' actions and her own action never exceed $r^2$. In particular, in every equilibrium,
\[
  \Ps(x_n\ne\theta)\ge\frac{1}{1+r^2}\qquad\text{for every }n.
\]

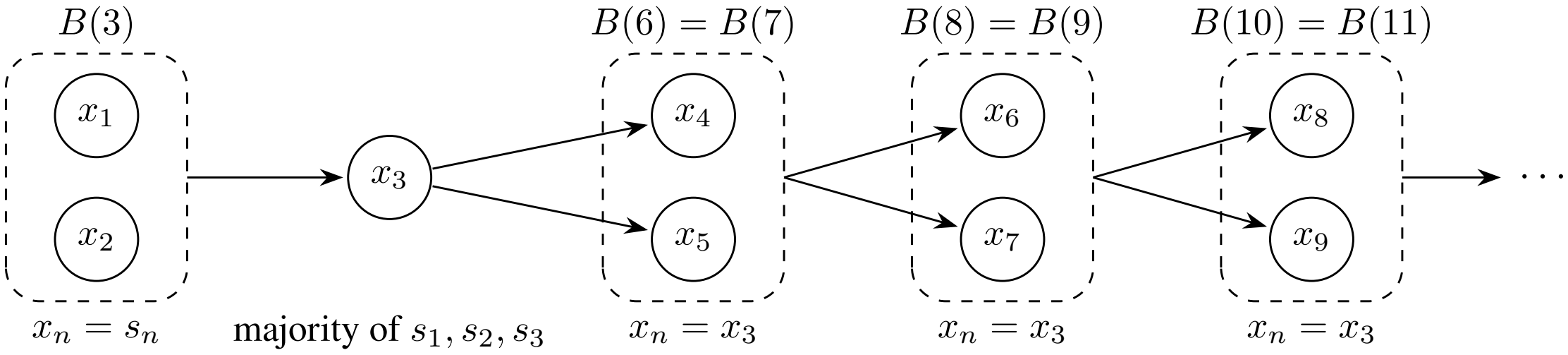
\begin{figure}[!htb]
\centering
\begin{tikzpicture}[observations,
    act/.style={agent,minimum size=7.8mm,inner sep=.5pt,font=\footnotesize}]
  \foreach \i/\j/\x/\B in {1/2/0/{B(3)},4/5/5.6/{B(6)=B(7)},6/7/8.5/{B(8)=B(9)},8/9/11.4/{B(10)=B(11)}}{
    \draw[dashed,rounded corners=9pt] (\x-.85,-1.16) rectangle (\x+.85,1.16);
    \node[detail] at (\x,1.43) {$\B$};
    \node[act] (a\i) at (\x,.58) {$x_{\i}$};
    \node[act] (a\j) at (\x,-.58) {$x_{\j}$};
  }
  \node[act] (a3) at (2.75,0) {$x_3$};
  \draw[sees] (.85,0) -- (a3);
  \foreach \j in {4,5} \draw[sees] (a3) -- (a\j);
  \foreach \j in {6,7} \draw[sees] (6.45,0) -- (a\j);
  \foreach \j in {8,9} \draw[sees] (9.35,0) -- (a\j);
  \draw[sees] (12.25,0) -- (13.2,0);
  \node at (13.6,0) {$\cdots$};
  \node[detail] at (0,-1.45) {$x_n=s_n$};
  \node[detail] at (2.75,-1.45) {majority of $s_1,s_2,s_3$};
  \foreach \x in {5.6,8.5,11.4} \node[detail] at (\x,-1.45) {$x_n=x_3$};
\end{tikzpicture}
\caption{Separate judgments without learning. An arrow points from the observed actions to an agent who observes them. The two agents in each dashed frame make separate judgments. The bottom row shows the decisions with binary signals. Both $x_4$ and $x_5$ are copies of $x_3$, so agent~6 learns as much from one of them as from both.}\label{fig:separate}
\end{figure}

Learning thus requires that someone observe two separate judgments. This is not sufficient, even if every late agent does so. In \Cref{fig:separate}, agents 1 and 2 observe nobody, agent~3 observes both of them, and agents 4 and 5 observe only agent~3. The remaining agents form pairs $(6,7),(8,9),\ldots$, and each of them observes exactly the two agents who precede her pair. Thus $d(B(n))=2$ for every $n\ge6$.

With the binary signals of \Cref{thm:learning}, $x_3$ is the majority of three signals and is correct with probability $\bh^3+3\bh^2\bl>\bh$ in either state. Agents 4 and 5 therefore copy $x_3$ even against their own signals. Agents 6 and 7 see two copies of the same decision and face the same choice as agents 4 and 5, and so on. Everyone after agent~3 repeats her action, and the probability of a mistake remains $\bl^3+3\bl^2\bh$ forever.

\section{Theorem 4 of \texorpdfstring{\citet{acemoglu_bayesian_2011}}{Acemoglu et al. (2011)}}\label{sec:dissent}

The theorem uses the following definitions. Write $x^n=(x_1,\ldots,x_n)$ for the history of the first $n$ actions. A finite neighborhood $B$ is \emph{non-persuasive} in equilibrium $\sigma$ if $1-\bh<\Ps(\theta=1\mid x_B)<1-\bl$ for every feasible $x_B$. In words, whatever an agent sees in $B$, she is still responsive to her private signals. The empty neighborhood is an obvious example. Denote the collection of these neighborhoods by $\mathcal U_\sigma$.

For a set $S\subseteq\mathbb N$ of agents, consider two conditions on the network topology.
\begin{enumerate}[label=\textup{(\roman*)},ref=\textup{(\roman*)},leftmargin=2.2em]
\item\label{cond:expanding} The network topology has \emph{expanding observations with respect to $S$} \citep[Definition~8]{acemoglu_bayesian_2011}, that is, with $\max\varnothing=0$,
\[
  \lim_{n\to\infty}\QQ_n\Bigl(\max_{b\in B(n)\cap S}b<K\Bigr)=0
  \qquad\text{for all }K.
\]
\item\label{cond:history} There exists some $\underline\varepsilon>0$ such that
\[
  \QQ_n(B(n)=\{1,\ldots,n-1\})\ge\underline\varepsilon
  \qquad\text{for all }n\in S.
\]
\end{enumerate}
By \ref{cond:expanding}, a late agent, whether in $S$ or not, is very likely to see a recent member of $S$. By \ref{cond:history}, each member of $S$ sees the entire history with probability at least $\underline\varepsilon$.

\begin{publishedfour}[\citealp{acemoglu_bayesian_2011}, p.~1216]
Let $(\FF_0,\FF_1)$ be an arbitrary signal structure and let $S\subseteq\mathbb N$. Let $\sigma$ be the equilibrium where agents break ties in favour of Action~0. Assume the network topology $\{\QQ_n\}_{n\in\mathbb N}$ has expanding observations with respect to $S$ and has a lower bound on the probability of observing the entire history of actions along $S$, i.e.\ there exists some $\underline\varepsilon>0$ such that
\[
  \QQ_n(B(n)=\{1,\ldots,n-1\})\ge\underline\varepsilon
  \quad\text{for all }n\in S.
\]
Assume further that for some positive integer $M$ and non-persuasive neighbourhoods $C_1,\ldots,C_M$, i.e.\ $C_i\in\mathcal U_\sigma$ for all $i=1,\ldots,M$, we have
\[
  \sum_{n\in S}\sum_{i=1}^M\QQ_n(B(n)=C_i)=\infty.
\]
Then, asymptotic learning occurs in equilibrium $\sigma$.
\end{publishedfour}

Theorem~4 gives an intuitive sufficient condition for learning in stochastic networks, even if private beliefs are bounded. It requires \ref{cond:expanding}, \ref{cond:history} and a divergent sum of the probabilities of non-persuasive neighborhoods. A leading example is the network in which each agent~$n$ observes nobody with probability $1/n$ and all her predecessors with probability $1-1/n$. It satisfies these conditions with $S=\mathbb N$, $M=1$ and $C_1=\varnothing$. Late agents almost always see the entire history, yet infinitely many agents observe nobody and bring in new information.

The theorem, however, claims more. It also allows neighborhoods that are neither the entire history nor one of $C_1,\ldots,C_M$, and it says nothing about them. This matters even if the only additional possibility is to observe one particular agent. The following example shows that the new information from agents with non-persuasive neighborhoods may then be insufficient for learning.\footnote{In Theorem~4 of the working paper version \citep{acemoglu_bayesian_2008}, the listed neighborhoods exhaust the alternatives to observing the entire history. Our example concerns the published statement.}

In our example, signals are binary as in \Cref{sec:original}, now with $\bh=2/3$ and $\bl=1/3$, so that $r=2$. Ties favor zero, as in the published theorem. We specify $B(1) = B(2) = \varnothing$ and $B(3) = \{1,2\}$. Agent 3's accuracy in either state is $\bh^3+3\bh^2\bl=20/27>2/3$, so anyone who sees only $x_3$ copies it even against her own signal. For $n\ge4$, draw $B(n)$ independently according to
\begin{equation}\label{eq:three}
 B(n)=
 \begin{cases}
  \varnothing &\text{with probability }a_n=1/n,\\
  \{3\}       &\text{with probability }b_n=1/\sqrt n,\\
  \{1,\ldots,n-1\} &\text{with probability }1-a_n-b_n .
 \end{cases}
\end{equation}
Take $S=\{4,5,\ldots\}$. All the hypotheses of the theorem hold. The probability of observing the whole history is at least $1/4$ and tends to one, which gives \ref{cond:expanding} and \ref{cond:history}. With $M=1$ and $C_1=\varnothing$, the double sum in the theorem is $\sum_{n\ge4}1/n=\infty$. Almost surely, infinitely many agents observe nobody and act on independent signals.

\begin{theorem}\label[theorem]{thm:dissent}
In the network \eqref{eq:three}, with the first three agents and the signal structure specified above, every hypothesis of the published Theorem~4 holds, yet
\[
  \liminf_{n\to\infty}\Ps(x_n\ne\theta)>0 .
\]
\end{theorem}

\begin{figure}[htbp]
\centering
\begin{tikzpicture}[observations,
    agent/.append style={minimum size=7.8mm,inner sep=.5pt,font=\footnotesize},
    unseen/.style={agent,draw=black!35,text=black!35}]
  \node[detail] at (0,.95) {neighborhood};
  \node[detail] at (2.45,.95) {probability};
  \node[detail] at (6.2,.95) {history $x^{n-1}$};
  \node[detail] at (11.0,.95) {decision of agent $n$};
  \foreach \y/\row/\B/\p/\one/\three in {
      0/a/{\varnothing}/{a_n}/unseen/unseen,
      -1.75/b/{\{3\}}/{b_n}/unseen/agent,
      -3.4/c/{\{1,\ldots,n-1\}}/{1-a_n-b_n}/agent/agent} {
    \node at (0,\y) {$\B$};
    \node at (2.45,\y) {$\p$};
    \node[\one] at (4.4,\y) {$x_1$};
    \node[\one] at (5.4,\y) {$x_2$};
    \node[\three] (three\row) at (6.4,\y) {$x_3$};
    \node[\one,draw=none] at (7.2,\y) {$\cdots$};
    \node[\one] at (8.0,\y) {$x_{n-1}$};
    \node[agent] (n\row) at (9.85,\y) {$x_n$};
  }
  \draw[sees] (threeb) to[out=40,in=145] node[detail,above,pos=.46,inner sep=1.5pt] {$x_3=0$} (nb);
  \draw[dashed,rounded corners=9pt] (3.8,-4.0) rectangle (8.6,-2.8);
  \draw[sees] (8.6,-3.4) -- (nc);
  \node[detail,anchor=west,align=left] at (10.4,0) {follows her signal\\$x_n=s_n$};
  \node[detail,anchor=west,align=left] at (10.4,-1.75) {copies agent~3\\$x_n=0$};
  \node[detail,anchor=west,align=left] at (10.4,-3.4) {follows the history\\$x_n=1$};
  \draw[decorate,decoration={brace,amplitude=5pt}] (13.2,.42) -- (13.2,-2.17);
  \node[detail,anchor=west,align=left] at (13.45,-.875) {$x_n=0$\\possible};
\end{tikzpicture}
\caption{The three possible neighborhoods of agent $n$ when $x_3=0$ and the odds of state~1 given the history exceed two. An arrow points from observed actions to agent $n$, and she does not observe the actions in gray. A later observer who sees $x_n=0$ cannot tell which of the first two cases occurred.}\label{fig:dissent}
\end{figure}
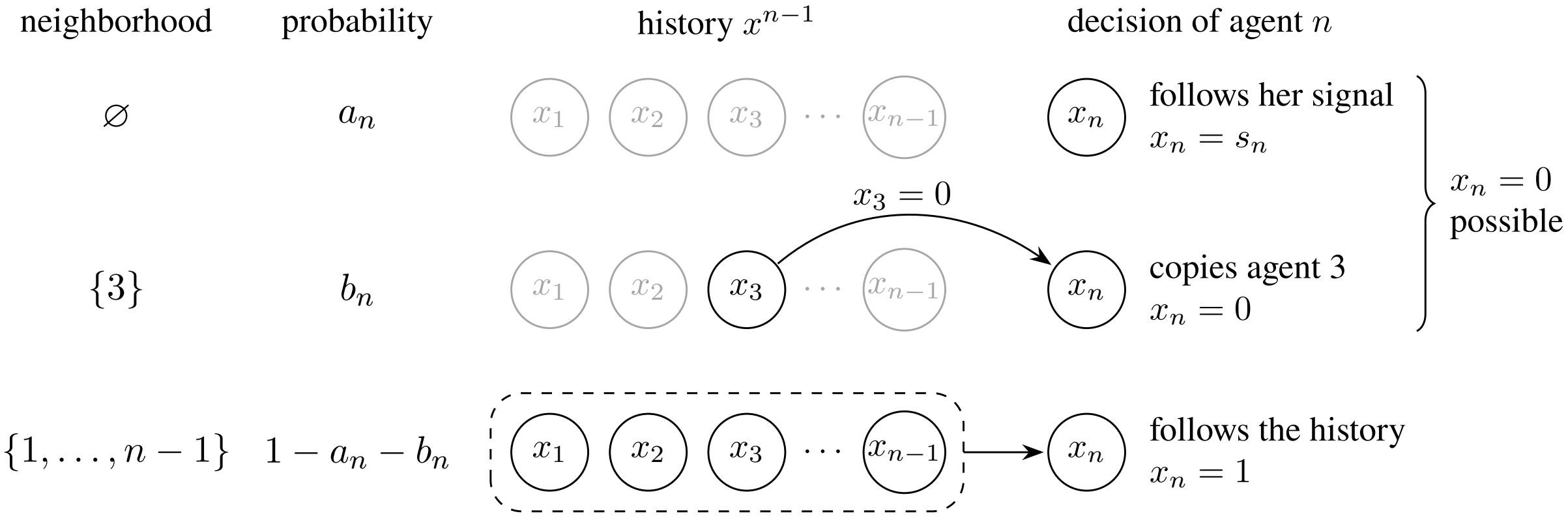

To see why a mistake can persist, suppose that $x_3=0$ and that the odds of state~1 given the whole history exceed two (\Cref{fig:dissent}). Since $r=2$, anyone who sees the whole history then chooses one, which is a mistake in state~0. A zero comes either from an isolated agent, who saw nobody, or from one who copied agent~3. The first tells us something new and the second does not, but an observer cannot distinguish between them. In state~0 the zero came from an isolated agent with probability $\bh a_n/(b_n+\bh a_n)$, which tends to zero even though isolated agents keep appearing.

Later zeros need not correct the mistake, because each of them is weak evidence. The probability of a zero is of order $1/\sqrt n$, but it differs across states by only $1/(3n)$. In \Cref{app:dissent} we show that in state~0, after the history $(1,0,0,1,1,1)$, the odds stay above two forever with positive probability. They then converge to a finite limit, although infinitely many isolated agents choose zero. The published proof rules this out. It claims that, for any $\varepsilon>0$, every zero lowers the belief in state~1 by at least a fixed amount if this belief is in $[1/2,1-\varepsilon]$. \Cref{app:fail} shows where the argument fails.

The theorem can be corrected. Its conclusion holds if the non-persuasive neighborhoods are frequent enough relative to all alternatives to full observation. Keep \ref{cond:expanding}, \ref{cond:history} and the convention that ties favor zero. Fix a finite list of distinct non-persuasive neighborhoods $C_1,\ldots,C_M$, and write
\[
 a_n=\sum_{i=1}^M\QQ_n(B(n)=C_i),\qquad
 w_n=1-\QQ_n(B(n)=\{1,\ldots,n-1\})
\]
for the probability of observing one of these neighborhoods and the probability of missing some part of the history. Omit the finitely many dates at which a listed neighborhood could be the full history, so that $0\le a_n\le w_n$, and set $0/0=0$. In \eqref{eq:three}, with $C_1=\varnothing$ as the only listed neighborhood, this $a_n$ is the one defined there and $w_n=a_n+b_n$.

\begin{theorem}[A sufficient condition for learning]\label[theorem]{thm:rates}
Suppose that conditions \ref{cond:expanding} and \ref{cond:history} hold for some $S\subseteq\mathbb N$. For any signal structure, asymptotic learning occurs in the equilibrium with ties favoring zero if
\begin{equation}\label{eq:rates}
  \sum_{n\in S}\frac{a_n^2}{w_n}=\infty .
\end{equation}
\end{theorem}

The expression $a_n^2/w_n$ has a simple explanation. Imagine an observer who sees every action but none of the realized neighborhoods. Suppose that the state is zero, yet the history $x^{n-1}$ favors state~1 so strongly that an agent who sees all of it chooses one whatever her signal. Let
\[
  \pi_i=\Ps(x_n=0\mid\theta=i,x^{n-1}),\qquad i\in\{0,1\},
\]
be the probability that agent $n$ chooses zero in state~$i$ given this history. A zero comes only from an agent who missed part of the history, so $\pi_0\le w_n$. Such an agent is at least as likely to choose zero in state~0 as in state~1, and strictly more likely if her neighborhood is listed. The difference $\pi_0-\pi_1$ is therefore at least a constant times $a_n$. The action at date~$n$ raises the logarithm of the observer's odds of state~0 in expectation by at least
\[
  \frac{(\pi_0-\pi_1)^2}{2\pi_0},
\]
which is at least a constant times $a_n^2/w_n$. The difference is squared because it matters twice. It determines how much a zero raises the odds of state~0, and how much more often a zero occurs in state~0 than in state~1. The same holds with the two states and actions interchanged.

Under \eqref{eq:rates} these increases add up to infinity, and the observer learns the state. By \ref{cond:expanding} and \ref{cond:history} the agents then learn as well, since every member of $S$ sees the entire history with probability at least $\underline\varepsilon$ and the others can copy recent members of $S$. The published condition $\sum_{n\in S}a_n=\infty$ does not compare $a_n$ with $w_n$. If agents with a listed neighborhood are the only ones who miss part of the history, $a_n=w_n$ and the two conditions coincide. In \eqref{eq:three}, by contrast, $a_n=1/n$ is small relative to $w_n=1/n+1/\sqrt n$, and the sum of $a_n^2/w_n=1/[n(1+\sqrt n)]$ converges. Infinitely many agents act on their own signals, but they are too rare among those who miss part of the history to ensure learning.

\newpage

\appendix

\section{Omitted proofs}\label{app:proofs}

\subsection{Proof of \texorpdfstring{\Cref{thm:learning}}{Theorem \ref{thm:learning}}}\label{app:bounded}

Signals are binary and ties favor the private signal. We first rewrite the decision rule in logarithms. For agent $n$ with social belief $q_n$, let
\[
  z_n=\log_r\frac{q_n}{1-q_n}.
\]
The private signal adds $1$ to $z_n$ if $s_n=1$ and $-1$ if $s_n=0$. The agent chooses one if the sum is positive, zero if it is negative, and follows her signal if it is zero. Hence she follows her private signal whenever $|z_n|\le1$ and ignores it whenever $|z_n|>1$. For a set $B$ of agents with actions $x_B=(x_k)_{k\in B}$, write
\[
 z(x_B)=\log_r
 \frac{\Ps(x_B\mid\theta=1)}{\Ps(x_B\mid\theta=0)}
\]
for the logarithm of the likelihood ratio of these actions, and $z$ for $z(x_B)$ when $B$ is clear. By \eqref{eq:odds}, an agent with neighborhood $B$ has $z_n=z$. The logarithms of the likelihood ratios of conditionally independent observations add up.

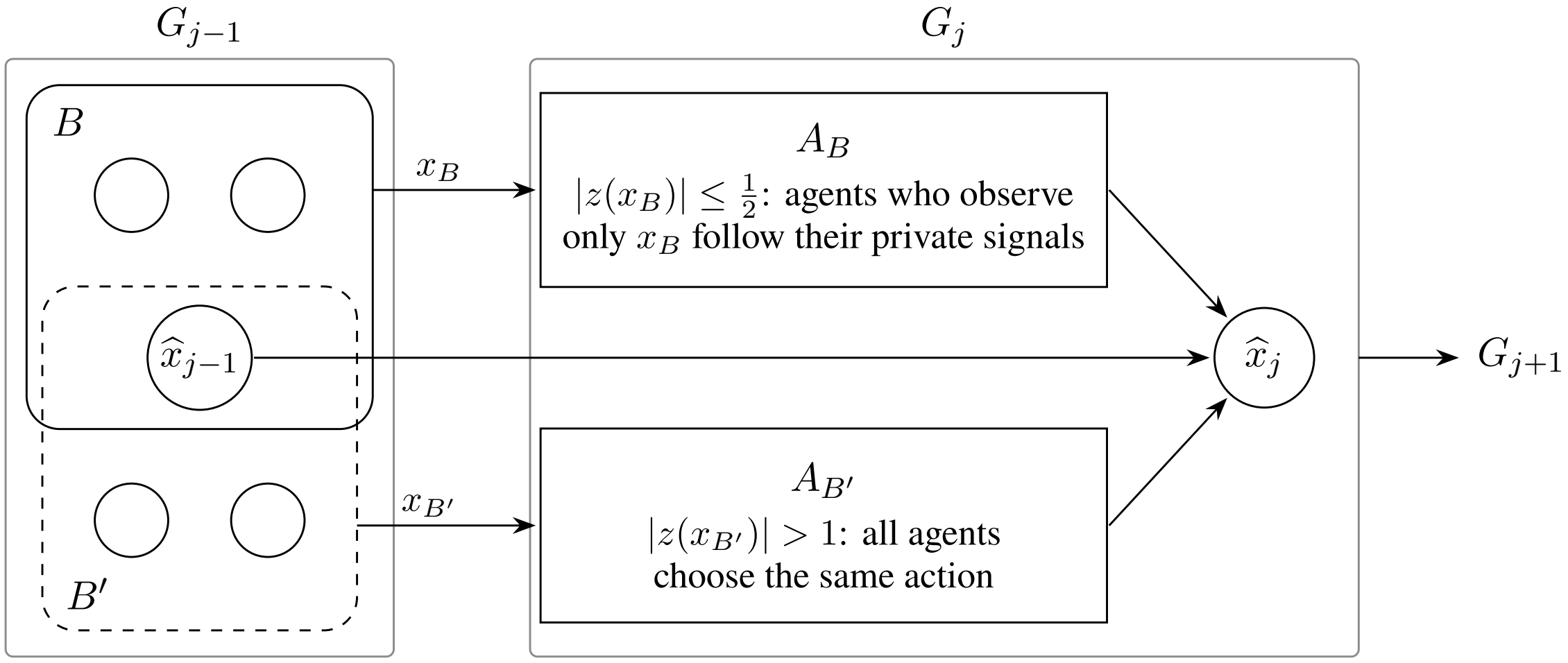
\begin{figure}[htbp]
\centering
\begin{tikzpicture}[observations,
    other/.style={agent,minimum size=7mm},
    region/.style={draw=black!45,rounded corners=2pt},
    set/.style={rounded corners=9pt},
    block/.style={draw=black,rectangle,fill=white,align=center,
      minimum width=5.4cm,minimum height=1.85cm,inner sep=3pt,outer sep=.6pt}]
  \draw[region] (0,-2.85) rectangle (3.7,2.85);
  \draw[region] (5.0,-2.85) rectangle (12.9,2.85);
  \node at (1.85,3.15) {$G_{j-1}$};
  \node at (8.95,3.15) {$G_j$};
  \draw[set] (.2,-.68) rectangle (3.5,2.6);
  \draw[set,dashed] (.35,-2.6) rectangle (3.35,.68);
  \node at (.6,2.25) {$B$};
  \node at (.78,-2.25) {$B'$};
  \node[other] at (1.2,1.55) {};
  \node[other] at (2.5,1.55) {};
  \node[agent] (old) at (1.85,0) {$\widehat x_{j-1}$};
  \node[other] at (1.2,-1.55) {};
  \node[other] at (2.5,-1.55) {};
  \node[block] (A) at (7.8,1.6) {$A_B$\\[1pt]
    {\footnotesize $|z(x_B)|\le\tfrac12$: agents who observe}\\[-2pt]
    {\footnotesize only $x_B$ follow their private signals}};
  \node[block] (Ap) at (7.8,-1.6) {$A_{B'}$\\[1pt]
    {\footnotesize $|z(x_{B'})|>1$: all agents}\\[-2pt]
    {\footnotesize choose the same action}};
  \node[agent] (new) at (12.0,0) {$\widehat x_j$};
  \draw[sees] (3.5,1.6) -- node[detail,above,pos=.4] {$x_B$} (A);
  \draw[sees] (3.35,-1.6) -- node[detail,above,pos=.4] {$x_{B'}$} (Ap);
  \draw[sees] (old) -- (new);
  \draw[sees] (A.east) -- (new);
  \draw[sees] (Ap.east) -- (new);
  \node (next) at (14.45,0) {$G_{j+1}$};
  \draw[sees] (12.9,0) -- (next);
\end{tikzpicture}
\caption{The groups $G_{j-1}$ and $G_j$ for one realization of the private signals. The sets $B$ and $B'$ are two elements of $\mathcal B_j$. Each consists of the agent who chooses $\widehat x_{j-1}$ and two other agents in $G_{j-1}$. Here $B$ satisfies the condition in \eqref{eq:induction} and $B'$ does not. The decision $\widehat x_j$ is based on $\widehat x_{j-1}$ and on actions in the sets $A_B$. The agents who connect them are not shown.}\label{fig:groups}
\end{figure}

We construct the groups $G_1,G_2,\ldots$ by induction. At the start of step $j$ we have a finite collection $\mathcal B_j$ of sets of agents such that
\begin{equation}\label{eq:induction}
 \text{for every realization of the private signals, some }
 B\in\mathcal B_j \text{ satisfies } |z(x_B)|\le \tfrac12 .
\end{equation}
For $j=1$ we take $\mathcal B_1=\{\varnothing\}$, since $z=0$ without any observation. For $j\ge2$ each $B\in\mathcal B_j$ consists of three agents in $G_{j-1}$. Which $B$ satisfies \eqref{eq:induction} depends on the realization, so for every $B\in\mathcal B_j$ we include in $G_j$ a set $A_B$ of agents who all observe $x_B$ and otherwise observe only earlier agents in $A_B$ (\Cref{fig:groups}). Given $x_B$, the actions in $A_B$ are functions of the private signals of agents in $A_B$. Actions that depend on the private signals of different agents are therefore conditionally independent given $\theta$ and $x_B$. We use this fact throughout. Step $j$ ends with a decision $\widehat x_j$ in $G_j$ such that $\Ps(\widehat x_j=\theta)\ge1-2^{-j}$, and with a collection $\mathcal B_{j+1}$ that again satisfies \eqref{eq:induction}.

The proof consists of six lemmas. The first four concern the agents in $A_B$ for a given $B$. All of them choose the same action if $|z|>1$ (\Cref{lem:copy}), but two agents in a set $F\subseteq A_B$ choose different actions if $|z|\le1/2$ (\Cref{lem:disagree}). Decisions $Z_d$, based on agents who observe only $x_B$, and $X_k$, based on agents in sets such as $F$, are correct with probability close to one if $|z|\le1$ and $d$ and $k$ are large (\Cref{lem:combine,lem:position}). In the induction step, these decisions yield $\widehat x_j$ (\Cref{lem:improve}) and $\mathcal B_{j+1}$ (\Cref{lem:next}).

\begin{lemma}\label[lemma]{lem:copy}
If $|z(x_B)|>1$, all agents in $A_B$ choose the same action.
\end{lemma}

\begin{proof}
The first agent in $A_B$ observes only $x_B$. Since $|z|>1$, she ignores her private signal and chooses one if $z>1$ and zero if $z<-1$. If all earlier agents in $A_B$ do the same, their actions reveal nothing beyond $x_B$. The next agent then also has $z_n=z$ and chooses the same action.
\end{proof}

Thus, if two agents in $A_B$ choose different actions, then $|z|\le1$, and all agents who observe only $x_B$ follow their private signals. We now construct a set $F\subseteq A_B$ in which two agents choose different actions whenever $|z|\le1/2$. This requires some care, because all private signals may be the same. We let the last agent in $F$ observe actions that are more likely in state~0 when they are all ones, and more likely in state~1 when they are all zeros.

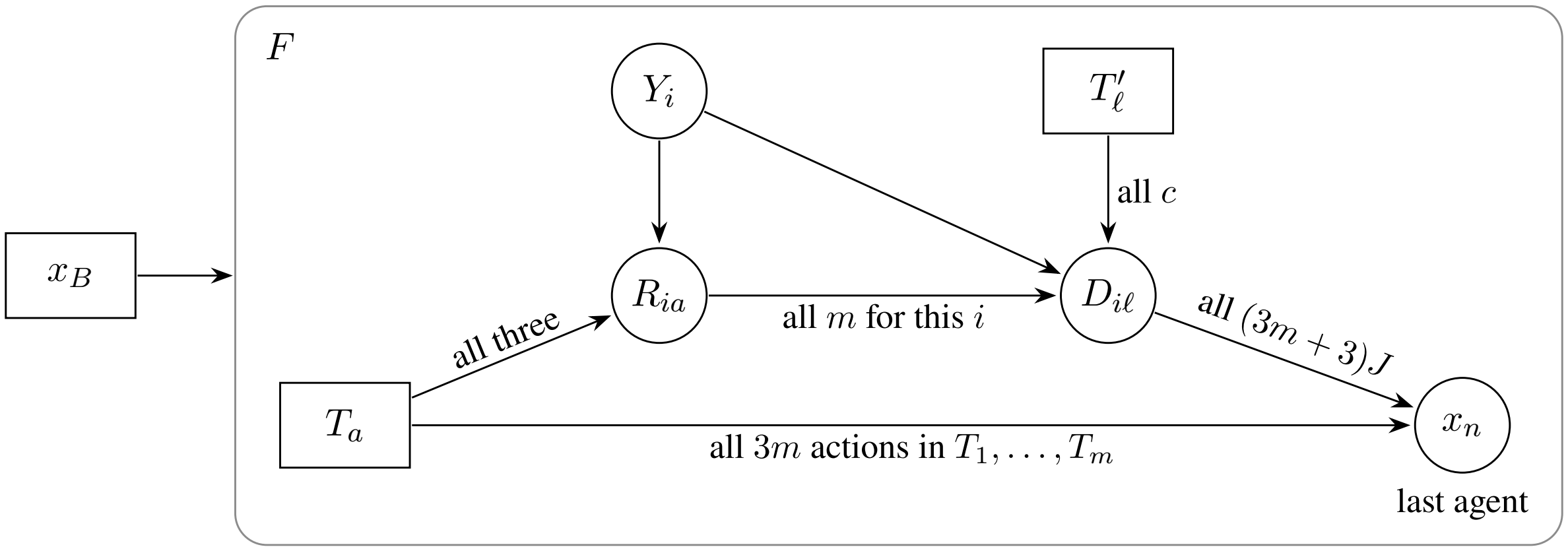
\begin{figure}[htbp]
\centering
\begin{tikzpicture}[observations]
  \draw[draw=black!45,rounded corners=9pt] (-1.1,-1.2) rectangle (12.2,4.2);
  \node at (-.65,3.8) {$F$};
  \node[several] (B) at (-2.75,1.5) {$x_B$};
  \draw[sees] (B) -- (-1.1,1.5);
  \node[several] (T) at (0,0) {$T_a$};
  \node[agent] (Y) at (3.15,3.35) {$Y_i$};
  \node[agent] (R) at (3.15,1.30) {$R_{ia}$};
  \node[several] (C) at (7.65,3.35) {$T'_\ell$};
  \node[agent] (D) at (7.65,1.30) {$D_{i\ell}$};
  \node[agent] (last) at (11.2,0) {$x_n$};
  \draw[sees] (T) -- node[detail,above,sloped]{all three} (R);
  \draw[sees] (Y) -- (R);
  \draw[sees] (Y) -- (D);
  \draw[sees] (R) -- node[detail,below]{all $m$ for this $i$} (D);
  \draw[sees] (C) -- node[detail,right]{all $c$} (D);
  \draw[sees] (D) -- node[detail,above,sloped]{all $(3m+3)J$} (last);
  \draw[sees] (T) -- node[detail,below]{all $3m$ actions in $T_1,\ldots,T_m$} (last);
  \node[detail,below=.5mm of last] {last agent};
\end{tikzpicture}
\caption{The set $F$. An arrow points from an observed action to the agent who observes it. The box $T_a$ represents a set of three actions, and the box $T'_\ell$ a set of $c$ actions. The arrow from $x_B$ means that all agents in $F$ observe $x_B$.}\label{fig:group}
\end{figure}

Let $m$, $c$ and $J$ be positive integers, which we choose in \Cref{lem:disagree}. The set $F$ contains $6m+3+cJ$ agents who observe only $x_B$. We divide their actions into $3m+3$ single actions $Y_1,\ldots,Y_{3m+3}$, $m$ sets $T_1,\ldots,T_m$ of three actions each, and $J$ sets $T'_1,\ldots,T'_J$ of $c$ actions each. The other agents in $F$ observe $x_B$ and the following actions, where $i\le 3m+3$, $a\le m$ and $\ell\le J$ (\Cref{fig:group}).
\begin{enumerate}[label=\textup{(\roman*)},leftmargin=2.2em]
\item For each $i$ and $a$, one agent observes $Y_i$ and the actions in $T_a$. Her action is $R_{ia}$.
\item For each $i$ and $\ell$, one agent observes $Y_i$, the actions in $T'_\ell$, and $R_{i1},\ldots,R_{im}$. Her action is $D_{i\ell}$.
\item The last agent observes all actions in $T_1,\ldots,T_m$ and all the $D_{i\ell}$.
\end{enumerate}

\begin{lemma}\label[lemma]{lem:disagree}
We can choose $m$, $c$ and $J$, depending only on $\bh$, such that two agents in $F$ choose different actions whenever $|z(x_B)|\le1/2$.
\end{lemma}

\begin{proof}
Let $|z|\le1/2$. The agents who observe only $x_B$ follow their private signals, so their actions reveal these signals.

The agent choosing $R_{ia}$ knows five private signals, namely $Y_i$, the three in $T_a$ and her own. Since $|z|\le1/2$, she chooses the action that the majority of the five signals favors. Suppose $R_{ia}=1$. If $Y_i=0$, at least three of the other four signals are ones. If $Y_i=1$, at least two of them are. For an agent who observes $Y_i=y$, observing $R_{ia}=1$ as well therefore adds
\[
 \gamma_y=\log_r
 \frac{\PP(\Bin(4,\bh)\ge 3-y)}{\PP(\Bin(4,\bl)\ge 3-y)}
\]
to $z_n$. We have $\gamma_0>\gamma_1>0$, because three or four ones are more likely in state~1, whereas exactly two ones are equally likely in both states.

Next, consider the agent choosing $D_{i\ell}$. Suppose that $R_{i1}=\cdots=R_{im}=1$ and that all actions in $T'_\ell$ are zeros. Given $Y_i$, the actions $R_{i1},\ldots,R_{im}$ depend on the private signals of different agents, so their contributions add up and
\[
 z_n=
 \begin{cases}
   z-1+m\gamma_0-c &\text{if }Y_i=0,\\
   z+1+m\gamma_1-c &\text{if }Y_i=1.
 \end{cases}
\]
Choose $m$ with $m(\gamma_0-\gamma_1)\ge8$ and let $c=\lceil 3+m\gamma_1\rceil$. Then $z_n>1$ if $Y_i=0$ and $z_n<-1$ if $Y_i=1$. Ones in $T'_\ell$ only increase $z_n$. Hence, if $R_{i1}=\cdots=R_{im}=1$,
\begin{equation}\label{eq:reaction}
 \begin{aligned}
  Y_i=0\quad&\Longrightarrow\quad D_{i\ell}=1 \text{ for every }\ell,\\
  Y_i=1\text{ and all actions in }T'_\ell\text{ are zeros}
  \quad&\Longrightarrow\quad D_{i\ell}=0 .
 \end{aligned}
\end{equation}

Finally, consider the last agent. Let $E$ be the event that all the actions she observes in $F$ are ones. On $E$ all actions in $T_1,\ldots,T_m$ are ones, so every $R_{ia}$ is one and \eqref{eq:reaction} applies. If all actions in $T_1,\ldots,T_m$ are ones and every $Y_i$ is zero, then $E$ occurs. Conversely, if $E$ occurs and some $T'_\ell$ contains only zeros, then every $Y_i$ is zero. In either state, the probability that no $T'_\ell$ contains only zeros is at most $(1-\bl^{\,c})^J$. Therefore
\[
 \Ps(E\mid\theta=1,x_B)\le\bh^{\,3m}\bl^{\,3m+3}+(1-\bl^{\,c})^J,
 \qquad
 \Ps(E\mid\theta=0,x_B)\ge\bl^{\,3m}\bh^{\,3m+3}.
\]
As $J\to\infty$, the ratio of the two bounds tends to $r^{-3}$. We choose $J$ so that this ratio is below $r^{-2}$. On $E$ the last agent then has $z_n<1/2-2<-1$. She chooses zero, while the agents she observes in $F$ chose one. By symmetry, she chooses one if all the actions she observes in $F$ are zeros. In every other case, two of the agents she observes in $F$ chose different actions.
\end{proof}

For $B=\varnothing$ we let $F$ consist of the first agents in the network. This is the example in \Cref{app:fail}, with $n_0=|F|$. If all private signals before that of the last agent are ones, then all the $Y_i$, all actions in the sets $T_a$ and $T'_\ell$, and all the $R_{ia}$ are ones. The agent choosing $D_{i\ell}$ has $z_n=1+m\gamma_1+c>1$. Thus all agents before the last one choose one.

\begin{figure}[htbp]
\centering
\begin{tikzpicture}[observations,
    region/.style={draw=black!45,rounded corners=9pt}]
  \draw[region] (-1.1,-1.85) rectangle (8.9,3.75);
  \node at (-.6,3.35) {$A_B$};
  \node[several] (B) at (-2.7,1.6) {$x_B$};
  \draw[sees] (B) -- (-1.1,1.6);
  \draw[region] (.2,2.0) rectangle (8.5,3.35);
  \node at (.6,3.0) {$F$};
  \node[detail] at (4.35,2.67) {two agents choose different actions if
    $|z|\le\tfrac12$};
  \node[several] (first) at (0,.75) {$N-1$};
  \node[several] (second) at (0,-1.05) {$N-1$};
  \node[agent] (U) at (2.2,.75) {$Z_0$};
  \node[agent] (V) at (2.2,-1.05) {$Z_0$};
  \node[agent] (W) at (4.4,-.15) {$Z_1$};
  \node (dots) at (6.05,-.15) {$\cdots$};
  \node[agent] (Z) at (7.75,-.15) {$Z_d$};
  \draw[sees] (first) -- (U);
  \draw[sees] (second) -- (V);
  \draw[sees] (U) -- (W);
  \draw[sees] (V) -- (W);
  \draw[sees] (W) -- (dots);
  \draw[sees] (dots) -- (Z);
  \node[align=center] (later) at (11.5,1.2) {later agents\\in $G_j$};
  \node[detail] at (6.1,-1.3) {almost always correct if $|z|\le1$\\
    and $d$ is large};
  \draw[sees] (8.5,2.67) -- (later);
  \draw[sees] (Z) -- (later);
\end{tikzpicture}
\caption{The set $A_B$, which now contains $F$ and the agents on whom $Z_d$ is based. Each box marked $N-1$ represents $N-1$ agents who observe only $x_B$, and each $Z_{d+1}$ is based on two decisions $Z_d$. The arrow from $x_B$ means that all agents in $A_B$ observe $x_B$. Later agents in $G_j$ who observe two different actions in $F$ know that $|z|\le1$, so they can follow $Z_d$.}\label{fig:decisions}
\end{figure}
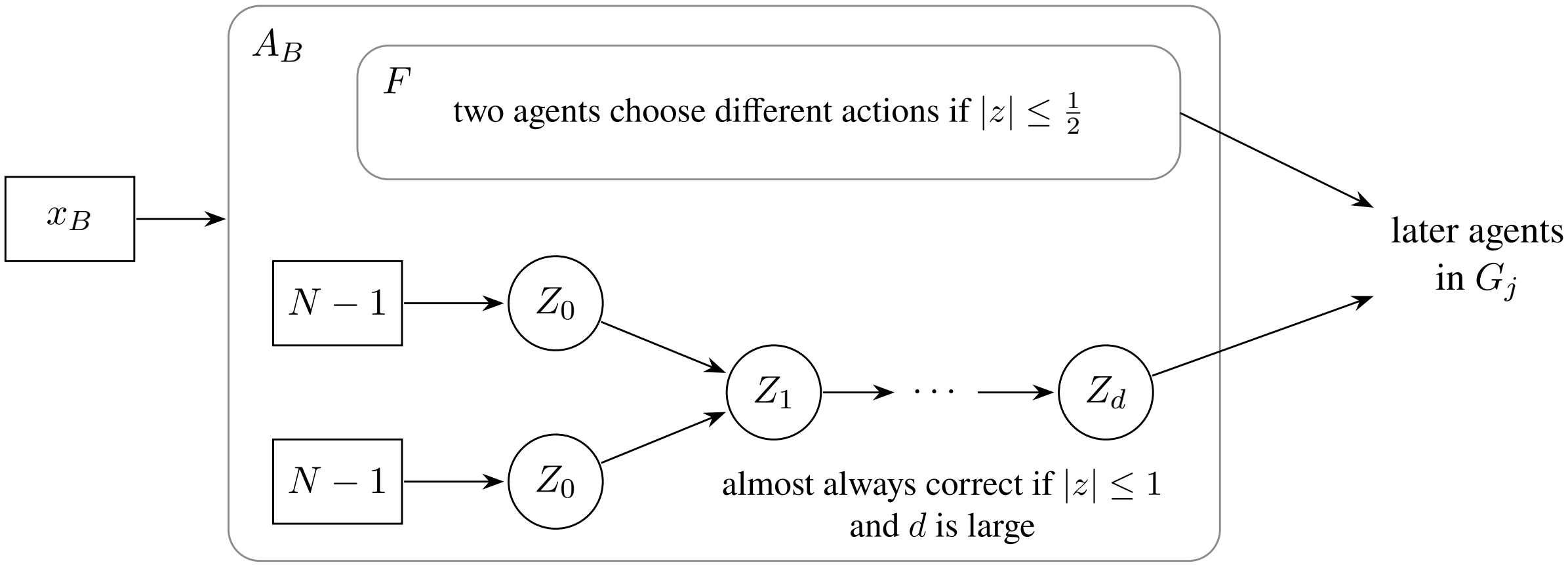

So far $A_B$ contains only $F$. We now add agents whose decisions are almost always correct if $|z|\le1$, although each of them observes only a bounded number of actions (\Cref{fig:decisions}). Let $N\ge5$ be odd. The agent choosing $Z_0$ observes $x_B$ and $N-1$ agents who observe only $x_B$. The agent choosing $Z_{d+1}$ observes $x_B$ and two decisions $Z_d$ that are constructed in this way from different agents. Thus $Z_d$ is based on $(N-1)2^d$ agents who observe only $x_B$.

\begin{lemma}\label[lemma]{lem:combine}
We can choose $N$, depending only on $\bh$, such that the following hold whenever $|z(x_B)|\le1$.
\begin{enumerate}[label=\textup{(\alph*)},leftmargin=2.2em]
\item If the $(N-1)2^d$ agents on whom $Z_d$ is based all choose $b$, then $Z_d=b$.
\item In each state $i$, the probability $t_d(i)=\Ps(Z_d\ne\theta\mid\theta=i,x_B)$ satisfies $0<t_0(i)<\bl$ and
\begin{equation}\label{eq:recursion}
   t_{d+1}(i)=\psi(t_d(i)),\qquad \psi(t)=t^2+2\bl t(1-t).
\end{equation}
Hence $t_d(i)\le\lambda^d$, where $\lambda=2\bl+(1-2\bl)\bl<1$.
\end{enumerate}
\end{lemma}

\begin{proof}
Suppose first that $|z|<1$. The agent choosing $Z_0$ knows $N$ private signals, including her own. Since $N$ is odd and $|z|<1$, she chooses the action that the majority of them favors. In either state her decision is incorrect with probability $\PP(\Bin(N,\bh)<N/2)$. Thus $t_0(0)=t_0(1)$, and this probability is below $\bl$ for large $N$.

Now suppose that $t_d(0)=t_d(1)=t<\bl$, and consider the agent choosing $Z_{d+1}$. Each decision $Z_d$ changes her $z_n$ by $\log_r[(1-t)/t]>1$ in favor of the state it names. If the two decisions are equal, they outweigh $z$ and her private signal, so she follows them. If they differ, they cancel out. Then $z_n=z$, and she follows her private signal. Her decision is therefore incorrect if both decisions are incorrect, or if one of them is incorrect and her private signal is incorrect too. The two decisions are conditionally independent, so in either state this has probability $t^2+2t(1-t)\bl=\psi(t)$. Since $\psi(t)/t=2\bl+(1-2\bl)t\le\lambda$ for $0<t\le\bl$, part~(b) follows by induction. Part~(a) also follows. If the $N-1\ge4$ agents observed by the agent choosing $Z_0$ all choose $b$, they outweigh $z$ and her private signal, and we have just seen that later agents follow two equal decisions.

It remains to consider $|z|=1$. Interchanging the states if necessary, let $z=1$. The argument is the same, except that $t_d(0)$ and $t_d(1)$ now differ. We show below that, for large $N$,
\begin{equation}\label{eq:errors}
  t_d(0)<\bl\qquad\text{and}\qquad r^{-2}\le\frac{t_d(1)}{t_d(0)}\le1
  \qquad\text{for all }d.
\end{equation}
Given \eqref{eq:errors}, each decision $Z_d$ still changes $z_n$ by more than one, because $[1-t_d(1)]/t_d(0)$ and $[1-t_d(0)]/t_d(1)$ are at least $[1-t_d(0)]/t_d(0)>r$. The agent choosing $Z_{d+1}$ thus follows two equal decisions. If the two decisions differ, she has
\[
  z_n=1+\log_r\frac{t_d(1)[1-t_d(1)]}{t_d(0)[1-t_d(0)]} .
\]
The fraction lies between $t_d(1)/t_d(0)$ and one, because $t_d(1)\le t_d(0)<1/2$. By \eqref{eq:errors}, $|z_n|\le1$, so she follows her private signal. As before, $t_{d+1}(i)=\psi(t_d(i))$ in each state $i$, and (a) and (b) follow.

To prove \eqref{eq:errors}, write $N=2\nu+1$ and $\xi_k=\PP(\Bin(N,\bh)=k)$. Compared with $|z|<1$, the decision $Z_0$ can change only if exactly $\nu$ of the $N$ private signals are ones. These signals add $-1$, which $z=1$ offsets, so the agent follows her own signal. It is one with conditional probability $\nu/N$. The event has probability $\xi_\nu$ in state~1 and $r\xi_\nu$ in state~0. Hence
\[
  t_0(1)=\sum_{k\le\nu}\xi_k-\frac{\nu}{N}\,\xi_\nu,\qquad
  t_0(0)=\sum_{k\le\nu}\xi_k+\frac{\nu}{N}\,r\xi_\nu .
\]
For $k\le\nu$, the ratio $\xi_{k-1}/\xi_k=k/[r(N-k+1)]$ is at most $1/r$, and it tends to $1/r$ as $N\to\infty$ if $\nu-k$ is fixed. Summing the geometric series gives $\sum_{k\le\nu}\xi_k/\xi_\nu\to r/(r-1)$. Therefore $t_0(1)/t_0(0)\to1/r$ and $t_0(0)\to0$ as $N\to\infty$.

If \eqref{eq:errors} holds up to $d$, then $t_d(0)\le\lambda^dt_0(0)$ and $t_{d+1}(1)\le t_{d+1}(0)$, because $\psi$ is increasing. Moreover,
\[
 \ln\frac{t_d(1)}{t_d(0)}-\ln\frac{t_{d+1}(1)}{t_{d+1}(0)}
 =\ln\frac{2\bl+(1-2\bl)t_d(0)}{2\bl+(1-2\bl)t_d(1)}
 \le \frac{1-2\bl}{2\bl}\,t_d(0) .
\]
Summing over $d$, we see that $\ln[t_d(1)/t_d(0)]$ is never below $\ln[t_0(1)/t_0(0)]$ by more than $(1-2\bl)t_0(0)/[2\bl(1-\lambda)]$, which tends to zero as $N\to\infty$. Since $t_0(1)/t_0(0)\to1/r>r^{-2}$, \eqref{eq:errors} holds for all $d$ if $N$ is large.
\end{proof}

To construct $\mathcal B_{j+1}$ we will need one decision equal to zero and another equal to one for the same realization. \Cref{lem:combine} does not provide them, because all agents who observe only $x_B$ may choose the same action. The agents in $F$, however, choose both actions if $|z|\le1/2$, so we also construct decisions based on them.

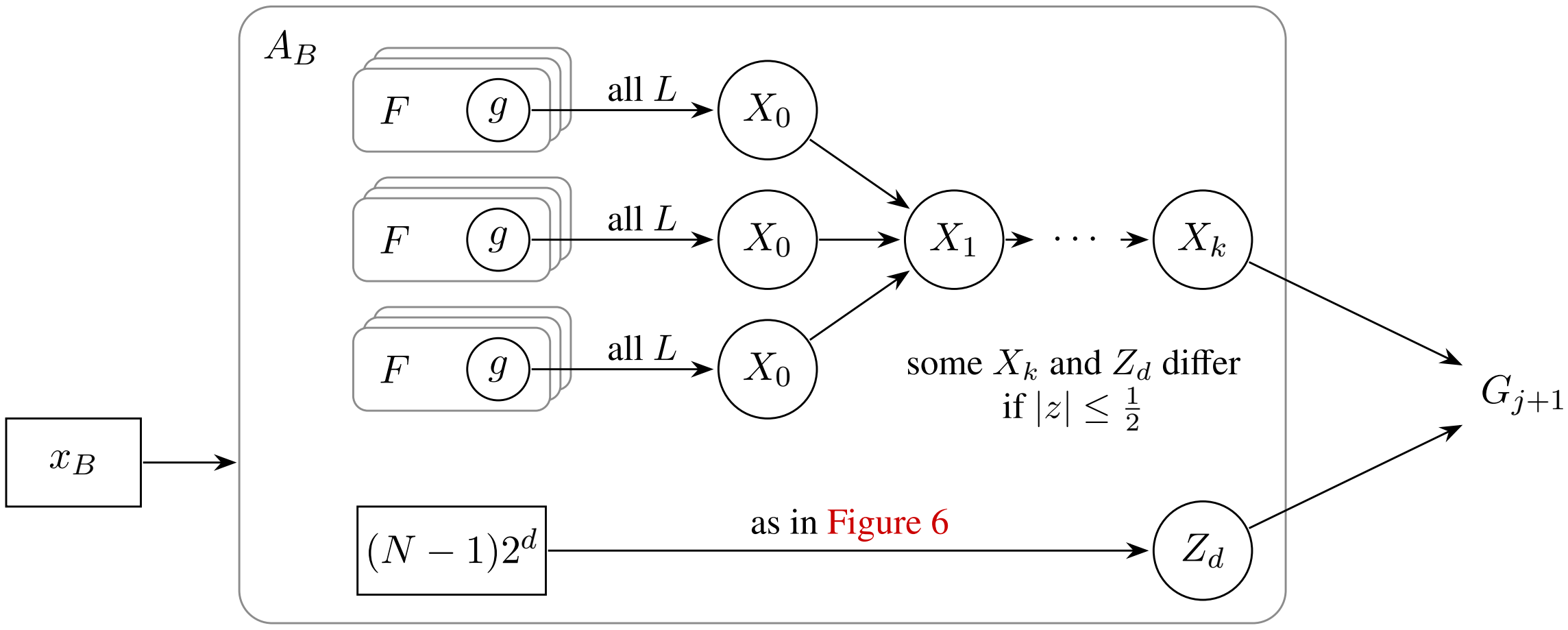
\begin{figure}[htbp]
\centering
\begin{tikzpicture}[observations,
    region/.style={draw=black!45,rounded corners=9pt},
    copy/.style={draw=black!45,rounded corners=4pt,fill=white}]
  \draw[region] (-1.1,-1.1) rectangle (9.0,4.85);
  \node at (-.6,4.45) {$A_B$};
  \node[several] (B) at (-2.7,.45) {$x_B$};
  \draw[sees] (B) -- (-1.1,.45);
  \foreach \y/\i in {3.85/1,2.6/2,1.35/3} {
    \foreach \s in {.2,.1,0}
      \draw[copy] (\s,\y-.4+\s) rectangle (1.9+\s,\y+.4+\s);
    \node at (.4,\y) {$F$};
    \node[agent,minimum size=6mm] (g\i) at (1.4,\y) {$g$};
    \node[agent] (X\i) at (4.0,\y) {$X_0$};
    \draw[sees] (g\i) -- node[detail,above,pos=.6] {all $L$} (X\i);
  }
  \node[agent] (one) at (5.8,2.6) {$X_1$};
  \node (dots) at (7.0,2.6) {$\cdots$};
  \node[agent] (X) at (8.2,2.6) {$X_k$};
  \foreach \i in {1,2,3} \draw[sees] (X\i) -- (one);
  \draw[sees] (one) -- (dots);
  \draw[sees] (dots) -- (X);
  \node[detail] at (6.95,1.15) {some $X_k$ and $Z_d$ differ\\
    if $|z|\le\tfrac12$};
  \node[several] (signals) at (.95,-.4) {$(N-1)2^d$};
  \node[agent] (Z) at (8.2,-.4) {$Z_d$};
  \draw[sees] (signals) -- node[detail,above] {as in \Cref{fig:decisions}} (Z);
  \node (next) at (11.3,1.1) {$G_{j+1}$};
  \draw[sees] (X) -- (next);
  \draw[sees] (Z) -- (next);
\end{tikzpicture}
\caption{The set $A_B$ with the decisions $X_k$ and $Z_d$. Each stack marked $F$ represents $L$ sets constructed in the same way as $F$, and $g$ marks the $g$-th agent in each of them. Each $X_{k+1}$ is based on three decisions $X_k$. The arrow from $x_B$ means that all agents in $A_B$ observe $x_B$. If $|z|\le1/2$, both actions are chosen in every set $F$, so we can find decisions $X_k$ and $Z_d$ that differ (\Cref{lem:next}). Agents in $G_{j+1}$ observe two such decisions together with $\widehat x_j$.}\label{fig:position}
\end{figure}

Number the agents in $F$ from $1$ to $|F|$, and construct further sets in the same way as $F$ from different agents in $A_B$. Fix $g\le|F|$. The agent choosing $X_0$ observes $x_B$ and the $g$-th agent in each of $L$ such sets. The agent choosing $X_{k+1}$ observes $x_B$ and three decisions $X_k$ that are constructed in this way from different sets (\Cref{fig:position}). Thus $X_k$ is based on the $g$-th agents in $L3^k$ sets.

\begin{lemma}\label[lemma]{lem:position}
We can choose $L$, depending only on $\bh$, such that the following hold for every $g$ whenever $|z(x_B)|\le1$.
\begin{enumerate}[label=\textup{(\alph*)},leftmargin=2.2em]
\item If the $L3^k$ agents on whom $X_k$ is based all choose $b$, then $X_k=b$.
\item In each state $i$, $0<\Ps(X_k\ne\theta\mid\theta=i,x_B)\le2^{-k}\bl/6$.
\end{enumerate}
\end{lemma}

\begin{proof}
Let agent $n$ be the $g$-th agent in one of the sets constructed in the same way as $F$, and let $\pi_i=\Ps(x_n=1\mid\theta=i,x_B)$. We first show that $0<\pi_0<\pi_1<1$. If agent $n$ always chose one given $x_B$, then $q_n>\bh$ would always hold. This is impossible, because the expectation of $q_n$ given $x_B$ is $\Ps(\theta=1\mid x_B)\le\bh$. By symmetry, she does not always choose zero. Every realization of finitely many private signals has positive probability in both states, so $0<\pi_i<1$. Her posterior belief $\Ps(\theta=1\mid I_n)$ is at least $1/2$ if $x_n=1$ and at most $1/2$ if $x_n=0$. It is not always equal to $1/2$, because it varies with her private signal. Hence $\Ps(\theta=1\mid x_n=1,x_B)>\Ps(\theta=1\mid x_n=0,x_B)$, which means that $\pi_1>\pi_0$.

Given $x_B$, the action $x_n$ is a function of the private signals of the agents in a finite set. There are finitely many such functions and thus finitely many possible pairs $(\pi_0,\pi_1)$. We can therefore choose the same $L$ for all $g$, $B$ and $x_B$.

Consider the agent choosing $X_0$. Given $\theta$ and $x_B$, the $L$ actions she observes are independent. Suppose she chose one whenever the fraction of ones exceeds $(\pi_0+\pi_1)/2$. By the law of large numbers, the probability of an incorrect decision would tend to zero as $L\to\infty$. Her equilibrium decision is at least as likely to be correct given $x_B$, and each state has probability at least $\bl$ given $x_B$. For large $L$ her decision is therefore incorrect with probability at most $\bl/6$ in each state. Moreover, each observed action changes $z_n$ in its favor by an amount that does not depend on $L$. For large $L$ she thus chooses $b$ if all $L$ actions are $b$.

Now suppose that $X_k$ is incorrect with probability at most $e\le\bl/6$ in each state. The agent choosing $X_{k+1}$ could follow the majority of the three decisions she observes. The majority is incorrect only if at least two of them are, which has probability at most $3e^2$. As above, her equilibrium decision is then incorrect with probability at most $3e^2/\bl\le e/2$ in each state. Each of the three decisions changes $z_n$ by more than one, so if they are equal, they outweigh $z$ and her private signal. By induction, this proves (a) and the upper bound in (b). The lower bound follows from (a), because the $L3^k$ agents all choose the incorrect action with positive probability.
\end{proof}

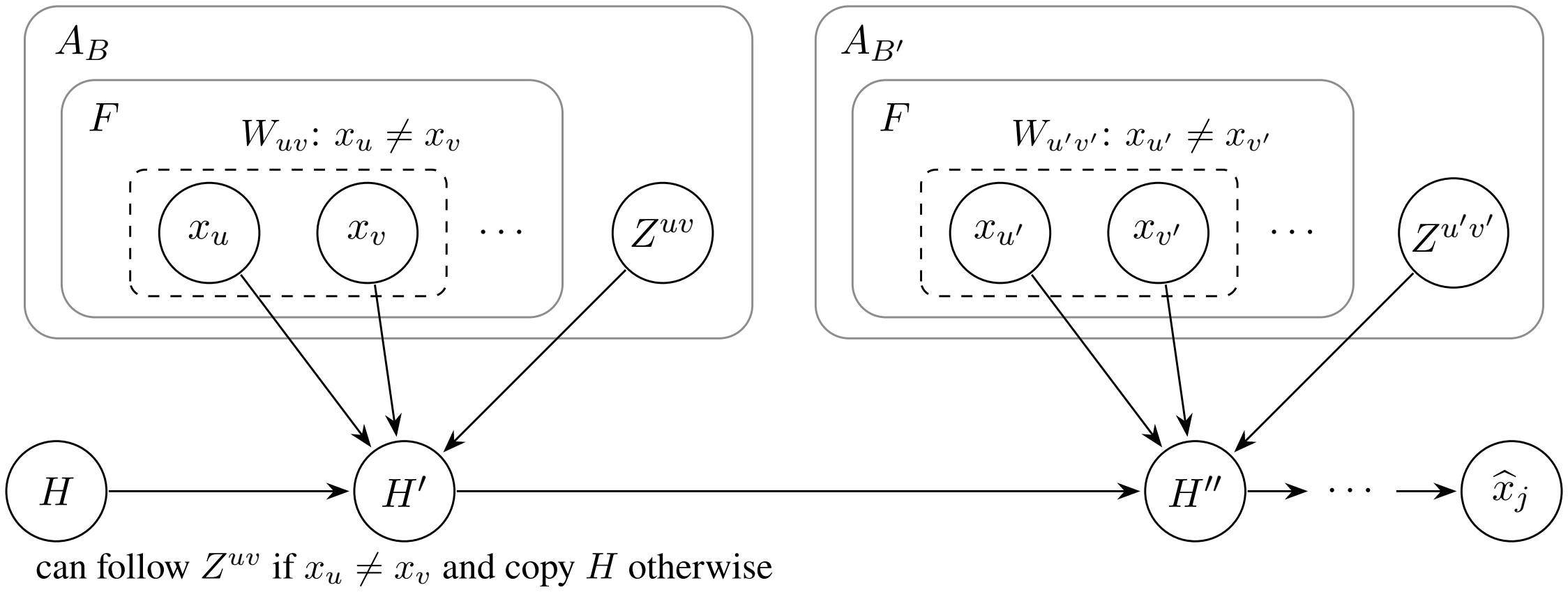
\begin{figure}[htbp]
\centering
\begin{tikzpicture}[observations,
    region/.style={draw=black!45,rounded corners=9pt}]
  \foreach \x/\p/\name in {0/{}/one,7.5/{'}/two} {
    \begin{scope}[xshift=\x cm]
      \draw[region] (0,2.0) rectangle (6.9,5.15);
      \node at (.55,4.8) {$A_{B\p}$};
      \draw[region] (.35,2.2) rectangle (5.1,4.45);
      \node at (.75,4.1) {$F$};
      \draw[dashed,rounded corners=4pt] (1.0,2.4) rectangle (4.0,3.6);
      \node[detail] at (3.1,3.92) {$W_{u\p v\p}$: $x_{u\p}\ne x_{v\p}$};
      \node[agent] (u\name) at (1.75,3.0) {$x_{u\p}$};
      \node[agent] (v\name) at (3.25,3.0) {$x_{v\p}$};
      \node at (4.55,3.0) {$\cdots$};
      \node[agent] (Z\name) at (6.05,3.0) {$Z^{u\p v\p}$};
    \end{scope}
  }
  \node[agent] (H) at (.3,.55) {$H$};
  \node[agent] (Hone) at (3.6,.55) {$H'$};
  \node[agent] (Htwo) at (11.1,.55) {$H''$};
  \node (dots) at (12.6,.55) {$\cdots$};
  \node[agent] (last) at (14.1,.55) {$\widehat x_j$};
  \foreach \name in {one,two}
    \foreach \src in {u,v,Z} \draw[sees] (\src\name) -- (H\name);
  \draw[sees] (H) -- (Hone);
  \draw[sees] (Hone) -- (Htwo);
  \draw[sees] (Htwo) -- (dots);
  \draw[sees] (dots) -- (last);
  \node[detail,below=0mm of Hone] {can follow $Z^{uv}$ if $x_u\ne x_v$ and copy
    $H$ otherwise};
\end{tikzpicture}
\caption{The construction of $\widehat x_j$. For each $B\in\mathcal B_j$, the set $A_B$ contains a set $F$ and a decision $Z^{uv}$ for each pair $(u,v)$ of agents in $F$. The figure shows two elements $B$ and $B'$ of $\mathcal B_j$ and one pair for each. The agent choosing $H'$ observes $H$, $x_u$, $x_v$ and $Z^{uv}$. The next agent observes $H'$ instead of $H$, together with the actions of some pair $(u',v')$ and $Z^{u'v'}$.}\label{fig:improve}
\end{figure}

We can now construct $\widehat x_j$. Let $A_B$ contain a set $F$ for each $B\in\mathcal B_j$ (\Cref{fig:improve}). Let $\mathcal P_j$ be the set of all pairs $(u,v)$ of agents who belong to the same set $F$, and let $W_{uv}=\{x_u\ne x_v\}$ be the event that they choose different actions. For each pair $(u,v)$, let $Z^{uv}$ be a decision $Z_d$ as in \Cref{lem:combine}, constructed for the same $B$ from agents outside $F$. We choose $d$ so large that, if $|z|\le1$, the decision $Z^{uv}$ is incorrect with probability at most $\eta$ in each state.

Let $H$ be the decision $\widehat x_{j-1}$ or, if $j=1$, the decision of an agent with an empty neighborhood. We improve on $H$ step by step. In each step a new agent in $G_j$ observes $H$, the actions $x_u$ and $x_v$ of some pair $(u,v)\in\mathcal P_j$, and $Z^{uv}$. Her decision $H'$ takes the place of $H$ in the next step. The decision in the last step is $\widehat x_j$.

\begin{lemma}\label[lemma]{lem:improve}
Suppose $\mathcal B_j$ satisfies \eqref{eq:induction}. Then we can choose $\eta$, the number of steps and the pair in each step such that $\Ps(\widehat x_j=\theta)\ge1-2^{-j}$. Moreover, $\Ps(H'=\theta)\ge\Ps(H=\theta)$ in each step.
\end{lemma}

\begin{proof}
Let $e=\Ps(H\ne\theta)$. By \eqref{eq:induction} and \Cref{lem:disagree}, at least one of the events $W_{uv}$ with $(u,v)\in\mathcal P_j$ occurs for every realization of the private signals. Hence
\[
  \sum_{(u,v)\in\mathcal P_j}\Ps(H\ne\theta,W_{uv})\ge e ,
\]
and some pair $(u,v)$ satisfies $\Ps(H\ne\theta,W_{uv})\ge e/|\mathcal P_j|$. The new agent observes this pair.

By \Cref{lem:copy}, $W_{uv}$ implies $|z|\le1$. Since $Z^{uv}$ and $W_{uv}$ are conditionally independent given $\theta$ and $x_B$, we have $\Ps(Z^{uv}\ne\theta,W_{uv})\le\eta$. The new agent could copy $H$ if $x_u=x_v$ and copy $Z^{uv}$ if $x_u\ne x_v$. Her decision would then be incorrect with probability
\[
 \Ps(H\ne\theta,W_{uv}^c)+\Ps(Z^{uv}\ne\theta,W_{uv})
      \le (1-1/|\mathcal P_j|)e+\eta .
\]
She could also always copy $H$. In equilibrium her decision is at least as likely to be correct as under either rule, so $\Ps(H'\ne\theta)\le\min\{e,(1-1/|\mathcal P_j|)e+\eta\}$.

After $\mu$ steps the probability of an incorrect decision is thus at most $(1-1/|\mathcal P_j|)^\mu+|\mathcal P_j|\eta$. Let $\eta=2^{-j-1}/|\mathcal P_j|$ and choose $\mu$ such that $(1-1/|\mathcal P_j|)^\mu\le2^{-j-1}$.
\end{proof}

It remains to construct $\mathcal B_{j+1}$. Each set in it consists of the agents who choose $\widehat x_j$, a decision $X_k$ and a decision $Z_d$. If $X_k$ and $Z_d$ differ, they favor different states. As $d$ increases, the social belief of an agent who observes the three decisions moves toward the state that $Z_d$ favors. It moves in small steps, so it must come close to $1/2$.

\begin{figure}[htbp]
\centering
\begin{tikzpicture}[observations,
    region/.style={draw=black!45,rounded corners=9pt},
    copy/.style={draw=black!45,rounded corners=4pt,fill=white}]
  \draw[region] (0,0) rectangle (8.3,4.2);
  \node at (.55,3.85) {$A_B$};
  \node at (.5,2.75) {(i)};
  \foreach \s in {.2,.1,0}
    \draw[copy] (1.1+\s,2.35+\s) rectangle (3.0+\s,3.15+\s);
  \node at (1.5,2.75) {$F$};
  \node[agent,minimum size=6mm] (g) at (2.5,2.75) {$g$};
  \node[detail] at (2.05,2.05) {$|F|L3^k$ sets};
  \node at (.5,1.05) {(ii)};
  \node[several] (signals) at (2.1,1.05) {$2(N-1)2^{d_*}$};
  \node[detail] at (2.1,.35) {agents who observe only $x_B$};
  \foreach \s in {.2,.1} {
    \node[agent] at (7.2+\s,2.75+\s) {};
    \node[agent] at (7.2+\s,1.05+\s) {};
  }
  \node[agent] (X) at (7.2,2.75) {$X_k$};
  \node[agent] (Z) at (7.2,1.05) {$Z_d$};
  \node[detail] at (7.1,.3) {$d=0,\ldots,d_*$};
  \draw[sees] (g) -- node[detail,above,pos=.55] {$g$-th agents in\\
    any $L3^k$ of these sets} (X);
  \draw[sees] (signals) -- node[detail,above] {any $(N-1)2^d$\\
    of these agents} (Z);
  \node[agent] (new) at (7.2,4.95) {$\widehat x_j$};
  \node at (9.2,2.7) {$\Longrightarrow$};
  \draw[region] (10.1,0) rectangle (14.6,5.45);
  \node at (10.8,5.05) {$\mathcal B_{j+1}$};
  \foreach \y/\d in {4.05/0,2.8/1,.75/{d_*}} {
    \draw[dashed,rounded corners=9pt] (10.4,\y-.53) rectangle (14.3,\y+.53);
    \node[agent,minimum size=8.5mm] at (11.1,\y) {$\widehat x_j$};
    \node[agent,minimum size=8.5mm] at (12.35,\y) {$X_k$};
    \node[agent,minimum size=8.5mm] at (13.6,\y) {$Z_{\d}$};
  }
  \node at (12.35,1.85) {$\vdots$};
\end{tikzpicture}
\caption{The construction of $\mathcal B_{j+1}$. The agents added in (i) and (ii) lead to several decisions $X_k$ and, for every $d\le d_*$, several decisions $Z_d$. Each dashed box on the right is an element of $\mathcal B_{j+1}$. It consists of the agent who chooses $\widehat x_j$, one agent who chooses a decision $X_k$ and one who chooses a decision $Z_d$.}\label{fig:collection}
\end{figure}
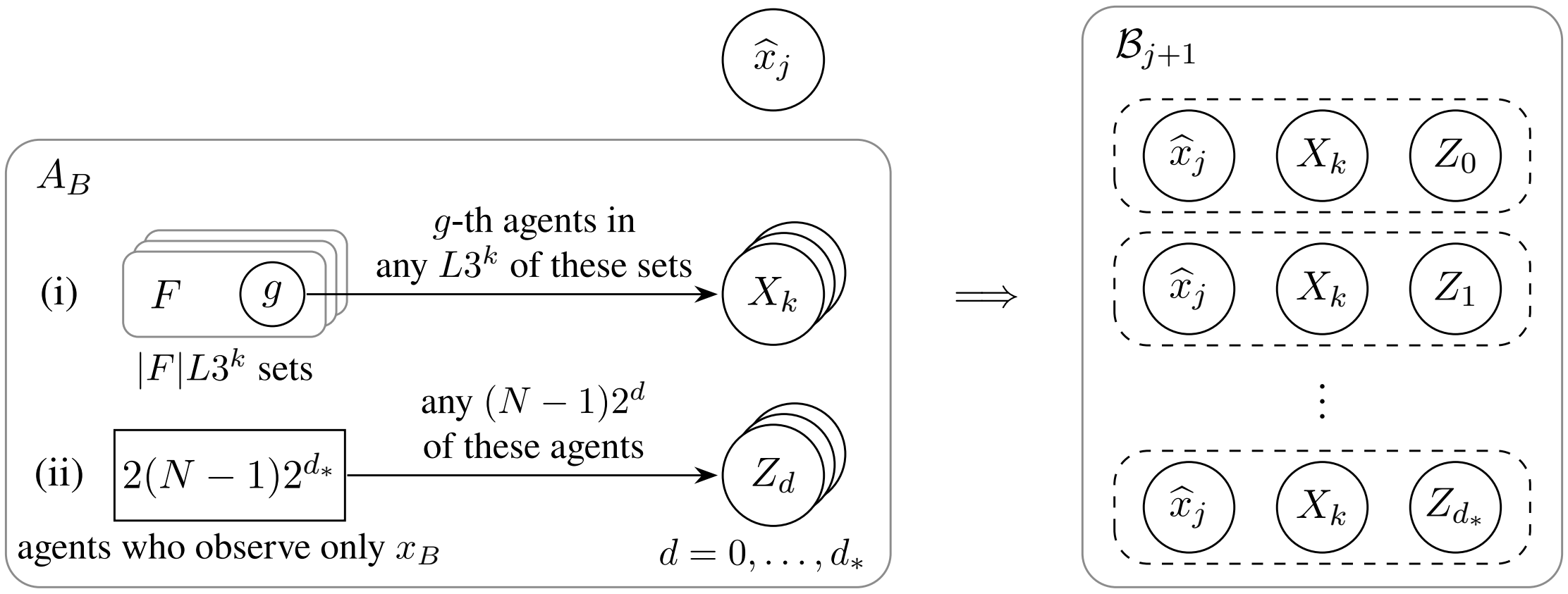

Fix $k$ and $d_*$. For each $B\in\mathcal B_j$ we add the following agents to $A_B$ (\Cref{fig:collection}).
\begin{enumerate}[label=\textup{(\roman*)},leftmargin=2.2em]
\item Add $|F|L3^k$ sets constructed in the same way as $F$. For every $g\le|F|$ and every choice of $L3^k$ of these sets, construct the decision $X_k$ based on their $g$-th agents.
\item Add $2(N-1)2^{d_*}$ agents who observe only $x_B$. For every $d\le d_*$ and every choice of $(N-1)2^d$ of these agents, construct the decision $Z_d$ based on them.
\end{enumerate}
The collection $\mathcal B_{j+1}$ contains all sets of three agents who choose $\widehat x_j$, $X_k$ and $Z_d$, where $X_k$ and $Z_d$ are constructed for the same $B$.

\begin{lemma}\label[lemma]{lem:next}
Suppose $\mathcal B_j$ satisfies \eqref{eq:induction}. Then we can choose $k$ and $d_*$ such that $\mathcal B_{j+1}$ satisfies \eqref{eq:induction}.
\end{lemma}

\begin{proof}
Fix a realization of the private signals and a set $B\in\mathcal B_j$ with $|z(x_B)|\le1/2$. We first find an action $b$ such that some $X_k$ equals $1-b$ and, for every $d\le d_*$, some $Z_d$ equals $b$. At least half of the agents added in (ii) choose the same action, which we call $b$. For every $d\le d_*$, one of the decisions $Z_d$ is based only on agents who choose $b$, so $Z_d=b$ by \Cref{lem:combine}(a). By \Cref{lem:disagree}, each of the $|F|L3^k$ sets in (i) contains an agent who chooses $1-b$. Hence there is a $g$ such that the $g$-th agent chooses $1-b$ in at least $L3^k$ of these sets. By \Cref{lem:position}(a), the decision $X_k$ based on these agents equals $1-b$.

Let $y$ be the realization of $\widehat x_j$. Keep this $X_k$ and consider the agents who observe $\widehat x_j=y$, $X_k=1-b$ and $Z_d=b$ for $d=0,\ldots,d_*$ (\Cref{fig:next}). The likelihood ratio of these three actions depends on $d$.

\begin{figure}[htbp]
\centering
\begin{tikzpicture}[observations,x=2.8cm,
    act/.style={agent,minimum size=8.6mm,inner sep=.5pt,font=\footnotesize}]
  \node[detail,anchor=east] at (-2.5,3.9) {$\widehat x_j=y$};
  \node[detail,anchor=east] at (-2.5,2.95) {$X_k=1-b$};
  \node[detail,anchor=east] at (-2.5,2.0) {$Z_d=b$};
  \fill[black!12] (-.5,-.13) rectangle (.5,.13);
  \draw[-{Stealth[length=2.2mm,width=1.6mm]}] (-2.6,0) -- (2.6,0);
  \foreach \p/\l in {-.5/{-\frac12},0/0,.5/{\frac12}} {
    \draw (\p,-.13) -- (\p,.13);
    \node[detail,below] at (\p,-.13) {$\l$};
  }
  \foreach \p/\d in {-2.2/{0},-.28/{d-1},.68/{d},2.2/{d_*}} {
    \draw[dashed,rounded corners=9pt] ($(\p,1.45)+(-.6cm,0)$) rectangle ($(\p,4.45)+(.6cm,0)$);
    \node[act] at (\p,3.9) {$\widehat x_j$};
    \node[act] at (\p,2.95) {$X_k$};
    \node[act] at (\p,2.0) {$Z_{\d}$};
    \draw[densely dotted] (\p,1.45) -- (\p,0);
    \fill (\p,0) circle[radius=1.8pt];
    \node[detail,anchor=east] at (\p,.85) {$\log_r\rho_{\d}$};
  }
  \node at (-1.24,2.95) {$\cdots$};
  \node at (1.44,2.95) {$\cdots$};
  \draw[{Stealth[length=1.8mm,width=1.4mm]}-{Stealth[length=1.8mm,width=1.4mm]}]
    (-.28,-.85) -- node[detail,below] {at most 1} (.68,-.85);
\end{tikzpicture}
\caption{The sets in $\mathcal B_{j+1}$ that share $\widehat x_j$ and $X_k$, drawn as dashed boxes. The observed actions are listed on the left, and $\rho_d$ is their likelihood ratio in favor of state $b$. As $d$ increases, $\log_r\rho_d$ moves from below zero to above zero in steps of at most one. One of the sets therefore falls in the shaded interval $[-1/2,1/2]$.}\label{fig:next}
\end{figure}
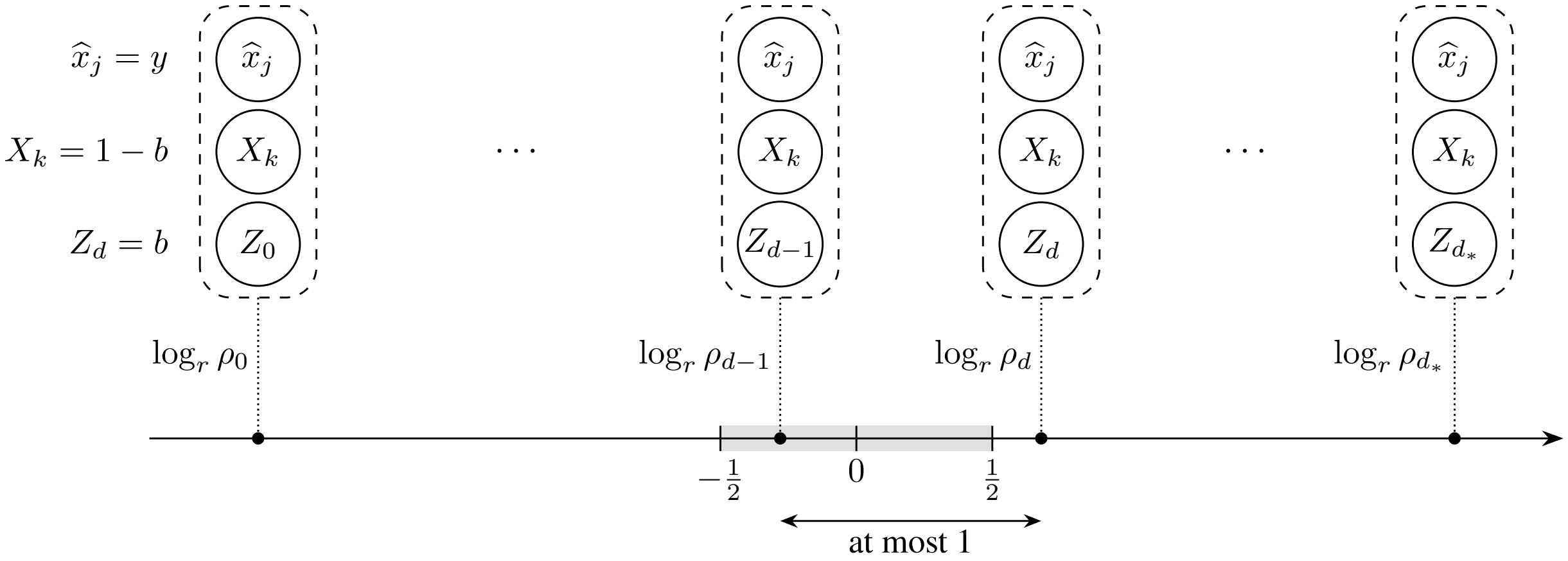

For $i\in\{0,1\}$, let $\pi_i(d)$ be the probability of these three actions in state $i$. The decisions $X_k$ and $Z_d$ depend on $x_B$ and on the private signals of different agents, none of whom affects $\widehat x_j$. Given $\theta$ and $x_B$, the three decisions are therefore independent, and
\[
 \pi_i(d)=\sum_{x_B}\Ps(\widehat x_j=y,x_B\mid\theta=i)\,
 \Ps(X_k=1-b\mid\theta=i,x_B)\,\Ps(Z_d=b\mid\theta=i,x_B),
\]
where the sum is over all possible values of $x_B$. Terms with $|z|>1$ are zero, because $X_k=Z_d$ by \Cref{lem:copy}. \Cref{lem:combine,lem:position} apply to all other terms. At least one of them is positive, namely the term for the realized value of $x_B$.

Let $\rho_d=\pi_b(d)/\pi_{1-b}(d)$. We first compare $\rho_{d+1}$ with $\rho_d$. Only the last factor in each term depends on $d$. Let $t$ be the probability that $Z_d$ is incorrect in the respective state, given $x_B$. By \eqref{eq:recursion}, replacing $d$ with $d+1$ multiplies the last factor by
\[
  \frac{1-\psi(t)}{1-t}=1+(1-2\bl)t\in[1,2\bh]\ \text{ in state }b,\qquad
  \frac{\psi(t)}{t}=2\bl+(1-2\bl)t\in[2\bl,1]\ \text{ in state }1-b.
\]
Since these bounds hold for every $x_B$, they also hold for $\pi_b$ and $\pi_{1-b}$. Hence $1\le\rho_{d+1}/\rho_d\le r$.

Next, we choose $k$ and $d_*$ such that $\rho_0<1<\rho_{d_*}$. As $k\to\infty$, \Cref{lem:position}(b) implies that $\pi_b(0)\to0$, while $\pi_{1-b}(0)$ is bounded away from zero because $t_0(1-b)>0$. We fix $k$ such that $\rho_0<1$. As $d\to\infty$, \Cref{lem:combine}(b) implies that $\pi_{1-b}(d)\to0$, while $\pi_b(d)$ is bounded away from zero because $X_k=1-b$ has positive probability in state $b$. We fix $d_*$ such that $\rho_{d_*}>1$. Since $\rho_d$ depends on the realization only through $B$, $g$, $b$ and $y$, which take finitely many values, one choice of $k$ and $d_*$ suffices.

Finally, let $d$ be the smallest number with $\rho_d\ge1$. Then $\log_r\rho_{d-1}<0\le\log_r\rho_d$, and the two logarithms differ by at most one. One of them therefore lies in $[-1/2,1/2]$, and the corresponding set in $\mathcal B_{j+1}$ satisfies the condition in \eqref{eq:induction}.
\end{proof}

\begin{proof}[Proof of \Cref{thm:learning}]
Since $\mathcal B_1=\{\varnothing\}$ satisfies \eqref{eq:induction}, \Cref{lem:improve,lem:next} let us construct $G_1,G_2,\ldots$. Every agent in $G_{j+1}$ observes $\widehat x_j$ or a decision $H$ that is at least as likely to be correct (\Cref{lem:improve}). She could copy it, so $\Ps(x_n=\theta)\ge1-2^{-j}$ for $n\in G_{j+1}$. Since groups are finite, $\Ps(x_n=\theta)\to1$.

Each agent observes at most three agents in the previous group and at most $\max\{|F|,L,N\}$ agents in her own group. Thus $|B(n)|\le M$ for $M=3+\max\{|F|,L,N\}$, which depends only on $\bh$. After $G_1$ all neighborhoods are nonempty, and agents observe only their own group and the previous one. Hence $\min_{b\in B(n)}b\to\infty$.
\end{proof}

\subsection{Proof of \texorpdfstring{\Cref{prop:separate}}{Proposition \ref{prop:separate}}}\label{app:separate}

\begin{proof}
Fix $\sigma\in\Sigma$. Let $\Gamma_n=(B(n),x_{B(n)},x_n)$ record whom agent $n$ observed, what they chose and what she chose. We show by induction that, almost surely,
\[
  \frac{1}{1+r^2}\le \Ps(\theta=1\mid \Gamma_n)\le\frac{r^2}{1+r^2}
  \qquad\text{for every }n.
\]
Equivalently, the odds of state~1 lie in $[1/r^2,r^2]$. The bounds continue to hold if we see only part of $\Gamma_n$, since the posterior probability is then an average of the probabilities given $\Gamma_n$.

Suppose the claim holds for all predecessors of $n$. Fix $B$ with $\QQ_n(B)>0$. If $B$ is empty, the social odds are one. This covers agent~1. Otherwise let $j=\max B$. Whenever $B(n)=B$, we have
\[
  B\setminus\{j\}\subseteq B(j)
\]
almost surely. Indeed, if $j$ missed any $i\in B\setminus\{j\}$, the two would have made separate judgments. Since $B(j)$ is independent of $B(n)$, the inclusion holds almost surely even without conditioning on $B(n)=B$.

We can therefore read all of $x_B$ from $\Gamma_j$. Agent $j$ chose $x_j$ and observed every other action in $x_B$. By induction and averaging, the odds given $x_B$ lie in $[1/r^2,r^2]$. These are also agent $n$'s social odds $q_n/(1-q_n)$ on $B(n)=B$, since her neighborhood draw is independent of the state and all earlier actions.

Finally, suppose we observe $x_n$ as well. If the social odds lie outside $[1/r,r]$, they already determine $x_n$, so the odds do not change. Otherwise the private signal multiplies the social odds by a factor in $[1/r,r]$, leaving the odds in $[1/r^2,r^2]$. Given the action, we average over the signals that lead to it. The bounds therefore hold however ties are broken. This proves the claim.

Since $\Gamma_n$ includes $x_n$, the conditional probability of a mistake is at least $1/(1+r^2)$. Hence $\Ps(x_n\ne\theta)\ge 1/(1+r^2)>0$ for every $n$, which rules out asymptotic learning.
\end{proof}

\subsection{Proofs of \texorpdfstring{\Cref{thm:dissent,thm:rates}}{Theorems \ref{thm:dissent} and \ref{thm:rates}}}\label{app:dissent}

\begin{proof}[Proof of \Cref{thm:dissent}]
Let $q^*(x^n)=\Ps(\theta=1\mid x^n)$ be the social belief of an agent who observes the entire history, a full observer for short, and write $O_n=q^*(x^n)/(1-q^*(x^n))$ for the odds of state~1 given the history. Consider the following history.
\[
 \begin{array}{c|rrrrrr}
          n&1&2&3&4&5&6\\ \hline
          x_n&1&0&0&1&1&1\\
          O_n&2&1&1/2&1&2&4
 \end{array}
\]
The first two actions cancel, so agent~3 follows her signal. At date~4, even a favorable signal leaves a full observer indifferent, and she chooses zero. Thus the one at date~4 reveals a private signal. At dates~5 and~6 both isolated agents and full observers follow their signals. Those who see only agent~3 choose zero throughout. Each of the last three ones therefore doubles the odds. The history $h=(1,0,0,1,1,1)$ has probability
\[
  \Ps(h\mid\theta=0)=\frac{(1-1/\sqrt5)(1-1/\sqrt6)}{729}>0.
\]
Appending any finite number of ones keeps the odds above two.

Now suppose the state is zero and condition on $h$. An agent who sees the full history makes a mistake whenever the odds before she acts exceed two. We show that the odds stay above two forever with positive probability.

Let $\tau=\inf\{n\ge7:O_n\le2\}$ and $\widetilde O_n=O_{n\wedge\tau}/4$ for $n\ge6$. In state~0 this is a stopped likelihood ratio, hence a martingale starting at one. Until it stops, the probabilities $\pi_i=\Ps(x_n=0\mid\theta=i,x^{n-1})$ of a zero in the two states are
\[
  \pi_0=b_n+\bh a_n,\qquad \pi_1=b_n+\bl a_n .
\]
A zero multiplies $\widetilde O_{n-1}$ by $\pi_1/\pi_0$ and a one multiplies it by $(1-\pi_1)/(1-\pi_0)$. The conditional second moment of this multiplier is
\[
 \pi_0\left(\frac{\pi_1}{\pi_0}\right)^2
 +(1-\pi_0)\left(\frac{1-\pi_1}{1-\pi_0}\right)^2
 =1+\frac{(\pi_0-\pi_1)^2}{\pi_0(1-\pi_0)}
 \le 1+\frac{2}{9n^{3/2}},
\]
since $n^{-1/2}\le\pi_0<1/2$ for $n\ge7$. After stopping, the multiplier is one. Iterating the bound gives
\[
  \mathbb E_\sigma[\widetilde O_n^2\mid\theta=0,h]\le
  \exp\!\left(\frac29\sum_{k=7}^\infty k^{-3/2}\right)
  \le \exp\!\left(\frac{4}{9\sqrt6}\right)<\frac65 .
\]
On $\{\tau\le n\}$ we have $\widetilde O_n\le1/2$. By Cauchy--Schwarz on the complement,
\[
 1=\mathbb E_\sigma[\widetilde O_n\mid\theta=0,h]
 \le \tfrac12+\sqrt{\tfrac65\,\Ps(\tau>n\mid\theta=0,h)} .
\]
Consequently $\Ps(\tau=\infty\mid\theta=0,h)\ge5/24$. The current neighborhood draw is independent of the history through $n-1$. Hence the probability of a mistake at date $n\ge7$ is at least $\tfrac12\Ps(h\mid\theta=0)\Ps(\tau>n-1\mid\theta=0,h)(1-a_n-b_n)$. Since full observation becomes arbitrarily likely,
\[
 \liminf_{n\to\infty}\Ps(x_n\ne\theta)
 \ge \frac{5}{48}\,\Ps(h\mid\theta=0)>4.67\times10^{-5}. \qedhere
\]
\end{proof}

In state~0, conditional on $h$, the stopped martingale converges almost surely. Thus on $\{\tau=\infty\}$ the odds almost surely have a finite limit of at least two.

For \Cref{thm:rates}, we again consider the belief $q^*(x^n)$ of an observer who sees $x^n$ but none of the realized neighborhoods. Write $e_n=\Ps(x_n\ne\theta)$.

\begin{lemma}\label[lemma]{lem:history}
Under conditions \ref{cond:expanding} and \ref{cond:history}, $e_n\to0$ if and only if $q^*(x^n)\to\theta$ almost surely.
\end{lemma}

\begin{proof}
The observer can copy $x_n$, so her minimum error $e^*_n=\mathbb E_\sigma[\min\{q^*(x^n),1-q^*(x^n)\}]$ is at most $e_n$. Since $q^*(x^n)$ is a bounded martingale, it converges to the conditional probability of state~1 given the infinite history. Thus $e^*_n\to0$ exactly when the history reveals the state almost surely.

Conversely, suppose $e^*_n\to0$. Let $\overline e=\limsup_{n\in S}e_n$. For any $\varepsilon>0$, choose $K$ so that all members of $S$ from $K$ onward have error at most $\overline e+\varepsilon$. A full observer can attain error $e^*_{n-1}$. Otherwise the agent can copy the latest observed member of $S$ if her index is at least $K$. The current draw is independent of all previous actions. By \ref{cond:expanding} the probability of finding no such member tends to zero. Optimality and \ref{cond:history} give
\[
  \overline e\le(1-\underline\varepsilon)(\overline e+\varepsilon).
\]
Letting $\varepsilon$ decrease to zero gives $\overline e=0$. By \ref{cond:expanding} the same copying argument now applies to every agent.
\end{proof}

Fix a feasible history $x^{n-1}$. For each state $i$ and each action $b$ write
\[
 \pi_i(b)=\Ps(x_n=b\mid\theta=i,x^{n-1}),\qquad
 \varphi_n(x^{n-1})=\frac12\sum_{b=0}^1
  \left(\sqrt{\pi_1(b)}-\sqrt{\pi_0(b)}\right)^2 .
\]
These probabilities average over $B(n)$. The number $\varphi_n(x^{n-1})$ measures how much the next action reveals. It is zero precisely when the two states give this action the same distribution. Put $V_n=2\sqrt{q^*(x^n)(1-q^*(x^n))}$, which equals one when the odds are one and zero when the state is known. Bayes' rule gives
\[
 \mathbb E_\sigma[V_n\mid x^{n-1}]
   =V_{n-1}\sum_{b=0}^1\sqrt{\pi_0(b)\pi_1(b)}
   =V_{n-1}\bigl(1-\varphi_n(x^{n-1})\bigr),
\]
since the predictive probability of either action cancels the denominator in the posterior. Taking expectations and summing over $n$, we obtain
\[
  \mathbb E_\sigma\sum_{n\ge1}V_{n-1}\varphi_n(x^{n-1})
      \le V_0=1.
\]
If $\sum_n \varphi_n(x^{n-1})=\infty$ almost surely, the limit of $V_n$ must therefore be zero. By \Cref{lem:history}, agents learn.

\begin{proof}[Proof of \Cref{thm:rates}]
Fix $n\in S$ and a history $x^{n-1}$. Let $b$ be the state less likely given $x^{n-1}$, choosing either one in case of equality. Write $\pi_i$ for the probability $\pi_i(b)$ of observing action $b$ in state $i$. Let $\zeta$ be the probability, averaged over the two states, that agent $n$ observes the entire history and chooses $b$. Since she misses part of the history with probability $w_n$, we have $(\pi_b+\pi_{1-b})/2\le\zeta+w_n$.

We claim that $\pi_b-\pi_{1-b}\ge\chi(\zeta+a_n)$ for a constant $\chi>0$ independent of $n$ and $x^{n-1}$. To see this, fix one neighborhood draw. The agent chooses $b$ when the likelihood ratio $\Lambda=d\FF_b/d\FF_{1-b}$ of her signal in favor of $b$ exceeds a cutoff, with equality decided by the tie rule. Such a choice is at least as likely in state $b$ as in state $1-b$. Indeed, its probability difference is the integral of $\Lambda-1$ over the signals leading to $b$, under $\FF_{1-b}$. If the cutoff is at least one, every term is nonnegative. Otherwise the omitted signals all have $\Lambda<1$ and the integral over all signals is zero.

For a listed neighborhood the difference is strictly positive, since both actions are strictly optimal for some signals of positive probability. There are only finitely many listed neighborhoods and action profiles, so these differences have a positive minimum. For a full observer the cutoff is at least one. Whenever she chooses $b$ with positive probability, the mean of $\Lambda$ on that event under $\FF_{1-b}$ is at least $\mathbb E_{\FF_{1-b}}[\Lambda\mid\Lambda\ge1]>1$. Thus the difference for a full observer is at least a fixed positive fraction of the average probability of choosing $b$. Averaging over the draws proves the claim.

If $a_n>0$, then $w_n>0$ and $\pi_b>0$. Keeping the term for $b$ in $\varphi_n(x^{n-1})$ gives
\[
 \varphi_n(x^{n-1})\ge
 \frac{(\pi_b-\pi_{1-b})^2}{2(\sqrt{\pi_b}+\sqrt{\pi_{1-b}})^2}
 \ge \frac{\chi^2}{8}\frac{(\zeta+a_n)^2}{\zeta+w_n}
 \ge \frac{\chi^2}{8}\frac{a_n^2}{w_n}.
\]
The last inequality follows from $(\zeta+a_n)/(\zeta+w_n)\ge a_n/w_n$. When $a_n=0$ the claimed lower bound is zero. By \eqref{eq:rates} the sum of the $\varphi_n$ diverges on every history, which proves the result.
\end{proof}

\section{Where the published proofs fail}\label{app:fail}

We begin with Theorem~3(c). Let $U_K=\{x_1=\cdots=x_K=1\}$. The argument on p.~1215 of \citet{acemoglu_bayesian_2011} assumes that $U_K$ has positive probability for every finite $K$. This assumption enters the proof in their Supplementary Appendix~B through the following lemma.

\begin{originallemma}[\citealp{acemoglu_bayesian_2011}, Supplementary Appendix~B, p.~8]
Assume that asymptotic learning occurs in some equilibrium $\sigma$, i.e., we have $\lim_{n\to\infty}\Ps(x_n=\theta)=1$. For some constant $K$, let $\mathcal D$ be the set of all subsets of $\{1,\ldots,K\}$. Then,
\[
  \lim_{n\to\infty}\min_{D\in\mathcal D}
  \Ps(x_n=\theta\mid x_k=1,\ k\in D)=1.
\]
\end{originallemma}

\noindent To prove the lemma, the authors let $\Delta=\Ps(x_k=1,\ k\le K)$, which is $\Ps(U_K)$, fix some $\widetilde D\in\mathcal D$ and write
\[
  \Ps(x_k=1,\ k\in\widetilde D)\ \ge\ \Delta\ >\ 0.
\]
The first inequality follows by inclusion. The error is the assertion $\Delta>0$. When $\Delta=0$, the minimum in their Lemma~12 includes a conditional probability given a null event.

In the network of \Cref{thm:learning}, the first $n_0=|F|$ agents form a set $F$ (\Cref{fig:group}). If the first $n_0-1$ private signals are ones, the first $n_0-1$ agents all choose one. But agent $n_0$ observes only some of these actions. Let $E$ be the event that all the actions she observes are ones. By the proof of \Cref{lem:disagree}, $\Ps(E\mid\theta=1)<r^{-2}\,\Ps(E\mid\theta=0)$. Even if $s_{n_0}=1$, her posterior belief that $\theta=1$ is below $1/2$, so she must choose zero on $E$. Since $U_{n_0-1}\subseteq E$, we have $\Ps(U_{n_0-1})>0$ and $\Ps(U_{n_0})=0$.

The key part of the authors' proof is to show that asymptotic learning implies
\begin{equation*}\tag{B12}\label{eq:B12}
  \lim_{n\to\infty}\Ps(\theta=1\mid x_k=1,\ k\in B(n))=1.
\end{equation*}
They use their Lemma~12 to show (pp.~9--11) that for any $\varepsilon>0$ there exists some $\widetilde K(\varepsilon)$ such that for any neighborhood $B$ with $|B|\le M$ and $\max_{b\in B}b\ge\widetilde K(\varepsilon)$,
\begin{equation*}\tag{B13}\label{eq:B13}
  \Ps(\theta=1\mid x_k=1,\ k\in B)\ge1-\varepsilon.
\end{equation*}
Since $\max_{b\in B(n)}b\to\infty$ almost surely, \eqref{eq:B13} implies \eqref{eq:B12}. In the network of \Cref{thm:learning}, \eqref{eq:B12} holds even without their Lemma~12. Here $|B(n)|\le M$ and $\min_{b\in B(n)}b\to\infty$. Since agents learn, a union bound shows that all of $n$'s neighbors are correct with probability approaching one in either state. Thus the belief in state~1 after observing only ones converges to one.

The proof fails at its last step (p.~11), where the assumption is used again. Since $\bl>0$, \eqref{eq:B12} implies that there exists some $\overline N$ such that
\[
  \Ps(\theta=1\mid x_k=1,\ k\in B(n))\ge1-\frac{\bl}{2}
  \qquad\text{for all }n\ge\overline N.
\]
The authors suppose that $x_k=1$ for all $k\le\overline N$, ``which is an event with positive probability for any state of the world $\theta$.'' If $x_k=1$ for all $k\le n$, where $n\ge\overline N$, then
\[
  \Ps(\theta=1\mid s_{n+1})+\Ps(\theta=1\mid x_k=1,\ k\in B(n+1))
  \ \ge\ \bl+1-\frac{\bl}{2}\ >\ 1,
\]
so $x_{n+1}=1$. By induction all agents choose one. If this happens with positive probability in state~0, asymptotic learning fails. The induction is correct, but the event with which it starts is impossible in this network. At $n=n_0$ the belief after observing only ones is below $1/2$, so $\overline N>n_0$ and $\Ps(U_{\overline N})=0$.

The proof is valid if, for every $K$, the first $K$ agents all choose one with positive probability in state~0. This is the case in Corollary~3 of \citet{acemoglu_bayesian_2011}, where each agent samples $M$ predecessors uniformly and independently. With positive probability agent~1 chooses one, agents $2,\ldots,K$ sample only agent~1, and all their signals favor one. All of them then choose one. If $M\ge2$, we can also choose $\overline N$ such that, with positive probability, every agent after $\overline N$ observes some agent $b\ge\widetilde K(\bl/2)$. These draws are independent of the first $\overline N$ actions, so the induction applies. The case $M=1$ is covered by part~(b). The corollary is therefore correct, although its published proof relies on part~(c).

We now turn to Theorem~4. Its proof in \citet[pp.~1229--1233]{acemoglu_bayesian_2011} studies the social belief $q^*(x^{n-1})=\Ps(\theta=1\mid x^{n-1})$ of an agent who observes the entire history. For $i=0,1$ let $\mathbb G_i$ be the distribution function of $p_n$ in state $i$. We state the authors' equations for agent $n$ instead of agent $n+1$. They measure the information in a zero by its likelihood ratio in favor of state~0,
\begin{equation*}\tag{A29}
 f_{n-1}(x^{n-1})=\frac{\Ps(x_n=0\mid\theta=0,x^{n-1})}
                       {\Ps(x_n=0\mid\theta=1,x^{n-1})} .
\end{equation*}
By Bayes' rule, the belief after agent $n$ chooses zero is
\begin{equation*}\tag{A30}\label{eq:A30}
 q^*((x^{n-1},0))=\left[1+\left(\frac{1}{q^*(x^{n-1})}-1\right)
                  f_{n-1}(x^{n-1})\right]^{-1},
\end{equation*}
so a zero multiplies the odds of state~0 by $f_{n-1}(x^{n-1})$. The authors claim that if $n\in S$ and $q^*(x^{n-1})\ge1/2$, then
\begin{equation*}\tag{A31}\label{eq:A31}
 f_{n-1}(x^{n-1})\ge1+\delta\qquad\text{for some }\delta>0,
\end{equation*}
where $\delta$ does not depend on $n$ or $x^{n-1}$. By \eqref{eq:A30}, this would imply that for every $\varepsilon>0$ there is a constant $K(\delta,\varepsilon)>0$ such that
\begin{equation*}\tag{A35}
 q^*(x^{n-1})-q^*((x^{n-1},0))\ge K(\delta,\varepsilon)
\end{equation*}
whenever $n\in S$ and $q^*(x^{n-1})\in[1/2,1-\varepsilon]$. Since infinitely many agents in $S$ choose zero, the belief could not converge to a limit in $(1/2,1)$. In the network \eqref{eq:three} it does so with positive probability.

The error is in the last step of the proof of \eqref{eq:A31} on p.~1231. The authors set aside probability $\underline\varepsilon$ of full observation. The remaining probability of each neighborhood $B\subseteq\{1,\ldots,n-1\}$ is
\[
 \widetilde\QQ_n(B)=
 \begin{cases}
  \QQ_n(B(n)=B), & B\ne\{1,\ldots,n-1\},\\
  \QQ_n(B(n)=B)-\underline\varepsilon, & B=\{1,\ldots,n-1\}.
 \end{cases}
\]
In state~$i$ an agent who observes $x_B$ chooses zero with probability ${\mathbb G_i(1-\Ps(\theta=1\mid x_B))}$, since ties favor zero. Hence
\[
 f_{n-1}(x^{n-1})=
 \frac{\underline\varepsilon\,\mathbb G_0(1-q^*(x^{n-1}))
       +\sum_B\widetilde\QQ_n(B)\,\mathbb G_0(1-\Ps(\theta=1\mid x_B))}
      {\underline\varepsilon\,\mathbb G_1(1-q^*(x^{n-1}))+\kappa},
\]
where
\[
 \kappa=\sum_B\widetilde\QQ_n(B)\,\mathbb G_1(1-\Ps(\theta=1\mid x_B)).
\]
By their Lemma~A1(c), $\mathbb G_0\ge\mathbb G_1$ and the ratio $\mathbb G_0/\mathbb G_1$ is nonincreasing. The sum in the numerator is therefore at least $\kappa$. Since $q^*(x^{n-1})\ge1/2$, it also follows that
\[
 f_{n-1}(x^{n-1})\ \ge\
 \frac{\underline\varepsilon\,\frac{\mathbb G_0(1/2)}{\mathbb G_1(1/2)}\,
       \mathbb G_1(1-q^*(x^{n-1}))+\kappa}
      {\underline\varepsilon\,\mathbb G_1(1-q^*(x^{n-1}))+\kappa}.
\]
Since $\mathbb G_0(1/2)>\mathbb G_1(1/2)$, the right side is increasing in $\mathbb G_1(1-q^*(x^{n-1}))$ and decreasing in $\kappa$ whenever both are positive. The authors then use the two inequalities
\[
 \mathbb G_1(1-q^*(x^{n-1}))\le\mathbb G_1(1/2),\qquad
 \kappa\ge\sum_B\widetilde\QQ_n(B)=1-\underline\varepsilon
\]
to conclude that
\[
 f_{n-1}(x^{n-1})\ \ge\
 \frac{\underline\varepsilon\,\mathbb G_0(1/2)+1-\underline\varepsilon}
      {\underline\varepsilon\,\mathbb G_1(1/2)+1-\underline\varepsilon}
 =1+\delta.
\]
The first inequality replaces $\mathbb G_1(1-q^*(x^{n-1}))$ by an \emph{upper} bound, which can raise the purported lower bound. The second is reversed, since $\mathbb G_1\le1$ implies $\kappa\le1-\underline\varepsilon$. Correcting the second inequality still leaves the bound equal to one when $\mathbb G_1(1-q^*(x^{n-1}))=0$ and $\kappa>0$.

In the network \eqref{eq:three} we have $\bh=2/3$. Suppose that $x_3=0$ and $q^*(x^{n-1})>2/3$, so that the odds of state~1 exceed two. Anyone seeing the whole history then has $q_n>\bh$ and chooses one, so $\mathbb G_1(1-q^*(x^{n-1}))=0$. A zero comes either from an agent who saw nobody or from one who copied agent~3. Hence
\begin{equation}\label{eq:dissent-ratio}
 f_{n-1}(x^{n-1})=\frac{b_n+\bh a_n}{b_n+\bl a_n}
           =1+\frac{1}{3\sqrt n+1}\longrightarrow1 .
\end{equation}
These conditions hold at arbitrarily late dates. After the history $(1,0,0,1,1,1)$ the odds of state~1 are four, and any finite number of further ones keeps them above two (\Cref{app:dissent}). Thus no $\delta>0$ satisfies \eqref{eq:A31}. For instance, after nine more ones, \eqref{eq:dissent-ratio} gives $f_{15}(x^{15})=14/13$, below the claimed bound $11/10$ for $\underline\varepsilon=1/4$.


\begin{thebibliography}{7}
\newcommand{\enquote}[1]{``#1''}
\expandafter\ifx\csname natexlab\endcsname\relax\def\natexlab#1{#1}\fi

\bibitem[\protect\citeauthoryear{Acemoglu, Dahleh, Lobel, and
  Ozdaglar}{Acemoglu et~al.}{2008}]{acemoglu_bayesian_2008}
\textsc{Acemoglu, D., M.~A. Dahleh, I.~Lobel, and A.~Ozdaglar} (2008):
  \enquote{Bayesian {Learning} in {Social} {Networks},} SSRN Working Paper No.
  1399883, May 11, 2008.

\bibitem[\protect\citeauthoryear{Acemoglu, Dahleh, Lobel, and
  Ozdaglar}{Acemoglu et~al.}{2011}]{acemoglu_bayesian_2011}
---\hspace{-.1pt}---\hspace{-.1pt}--- (2011): \enquote{Bayesian {Learning} in
  {Social} {Networks},} \emph{The Review of Economic Studies}, 78, 1201--1236.

\bibitem[\protect\citeauthoryear{Banerjee}{Banerjee}{1992}]{banerjee_simple_1992}
\textsc{Banerjee, A.~V.} (1992): \enquote{A {Simple} {Model} of {Herd}
  {Behavior},} \emph{The Quarterly Journal of Economics}, 107, 797--817.

\bibitem[\protect\citeauthoryear{Bikhchandani, Hirshleifer, Tamuz, and
  Welch}{Bikhchandani et~al.}{2024}]{bikhchandani_information_2024}
\textsc{Bikhchandani, S., D.~Hirshleifer, O.~Tamuz, and I.~Welch} (2024):
  \enquote{Information {Cascades} and {Social} {Learning},} \emph{Journal of
  Economic Literature}, 62, 1040--1093.

\bibitem[\protect\citeauthoryear{Bikhchandani, Hirshleifer, and
  Welch}{Bikhchandani et~al.}{1992}]{BHW1992}
\textsc{Bikhchandani, S., D.~Hirshleifer, and I.~Welch} (1992): \enquote{A
  Theory of Fads, Fashion, Custom, and Cultural Change as Informational
  Cascades,} \emph{Journal of Political Economy}, 100, 992--1026.

\bibitem[\protect\citeauthoryear{Smith and Sørensen}{Smith and
  Sørensen}{2000}]{smith_pathological_2000}
\textsc{Smith, L. and P.~Sørensen} (2000): \enquote{Pathological {Outcomes} of
  {Observational} {Learning},} \emph{Econometrica}, 68, 371--398.

\bibitem[\protect\citeauthoryear{Sugano}{Sugano}{2026}]{sugano_social_2026}
\textsc{Sugano, T.} (2026): \enquote{Social Learning on Deterministic
  Networks,} arXiv:2612.21919v1.

\end{thebibliography}
\end{document}